\documentclass[11pt]{amsart}
\usepackage[a4paper,margin=1in]{geometry}
\usepackage[T1]{fontenc}
\usepackage{lmodern}
\usepackage{amsmath,amssymb,amsthm,mathtools,mathrsfs}
\usepackage{microtype,hyperref}
\usepackage{enumitem}
\usepackage{subcaption}
\usepackage{comment}
\hypersetup{colorlinks=true,citecolor=black,linkcolor=black,urlcolor=blue}
\numberwithin{equation}{section}

\newcommand{\R}{\mathbb R}
\newcommand{\I}{\mathcal I}
\newcommand{\J}{\mathcal J}
\newcommand{\Q}{\mathcal Q}

\newcommand{\D}{\mathcal D}
\newcommand{\M}{\mathcal M}
\newcommand{\K}{\mathcal K}
\newcommand{\X}{\mathcal X}
\newcommand{\Y}{\mathcal Y}
\newcommand{\LL}{\mathcal L}

\newcommand{\BV}{\mathrm{BV}}

\newcommand{\Sym}{\R^{3\times3}_{\mathrm{sym}}}

\newcommand{\Lip}{\operatorname{Lip}}
\newcommand{\dist}{\operatorname{dist}}

\newtheorem{theorem}{Theorem}[section]
\newtheorem{lemma}[theorem]{Lemma}
\newtheorem{proposition}[theorem]{Proposition}
\newtheorem{definition}[theorem]{Definition}
\newtheorem{corollary}[theorem]{Corollary}
\newtheorem{remark}[theorem]{Remark}

\begin{document}

\title[Dislocation cell structures in ductile single crystals]{Dislocation cell structures in ductile single crystals: Cells beat Gau{\ss}}
\author{M.~Ortiz}
\address{Division of Engineering and Applied Science, California Institute of Technology,
1200 E.~California Blvd., Pasadena, CA 91125 USA; Centre Internacional de M\`etodes
Num\`erics a l'Enginyeria (CIMNE), Universitat Polit\`ecnica de Catalunya,
Jordi Girona 1, 08034 Barcelona, Spain}
\email{ortiz@caltech.edu}

\begin{abstract}
We formulate small-strain single-crystal slip evolution as a full-trajectory diagonal energy--dissipation game. Elastic minimization and positive quadratic slip hardening yield a uniformly positive, self-adjoint reduced operator on $L^2(\Omega;\R^N)$, retaining the full crystallographic dissipation $\tau_0\|\dot\gamma\|_1$. Using a measure-valued game-theoretical formulation of problems of evolution, we establish existence, uniqueness, viscous and temporal Galerkin approximation, and Lipschitz evolution on completed loading graphs. The geometrical model aims to represent the nucleation of dislocations at distributed point sources, their expansion and mutual impingement, and their entanglement into walls delimiting the domains of influence of the sources. We model dislocation entanglement by imposing zero pairwise Gau{\ss} linking on realized histories, leaving frozen-state competitors unrestricted. Under a cell-confined dislocation-current resolution, piecewise-constant slips satisfy this constraint exactly. Strong $L^2$ full-trajectory recovery preserves hardening energy, dissipation and bounded-competitor diagonal defects, identifying the constrained sequential envelope with the unconstrained defect. An anisotropic, slip-system-resolved dislocation wall energy based on line tension introduces an intrinsic length scale while preserving the exact zero-tension game. Under suitable joint limits of line tension and spatial resolution, both continuum and tetrahedral wall games recover the same unconstrained envelope and Nash evolution. 
\end{abstract}

\maketitle

\begin{center}
Dedicated to the memory of R.J.~Clifton, revered teacher and mentor. 
\end{center}

\tableofcontents

\section{Introduction}\label{sec:intro}

\begin{figure}[htbt]
    \centering
    \begin{subfigure}[t]{0.475\textwidth}
        \centering
        \includegraphics[width=\textwidth]
        {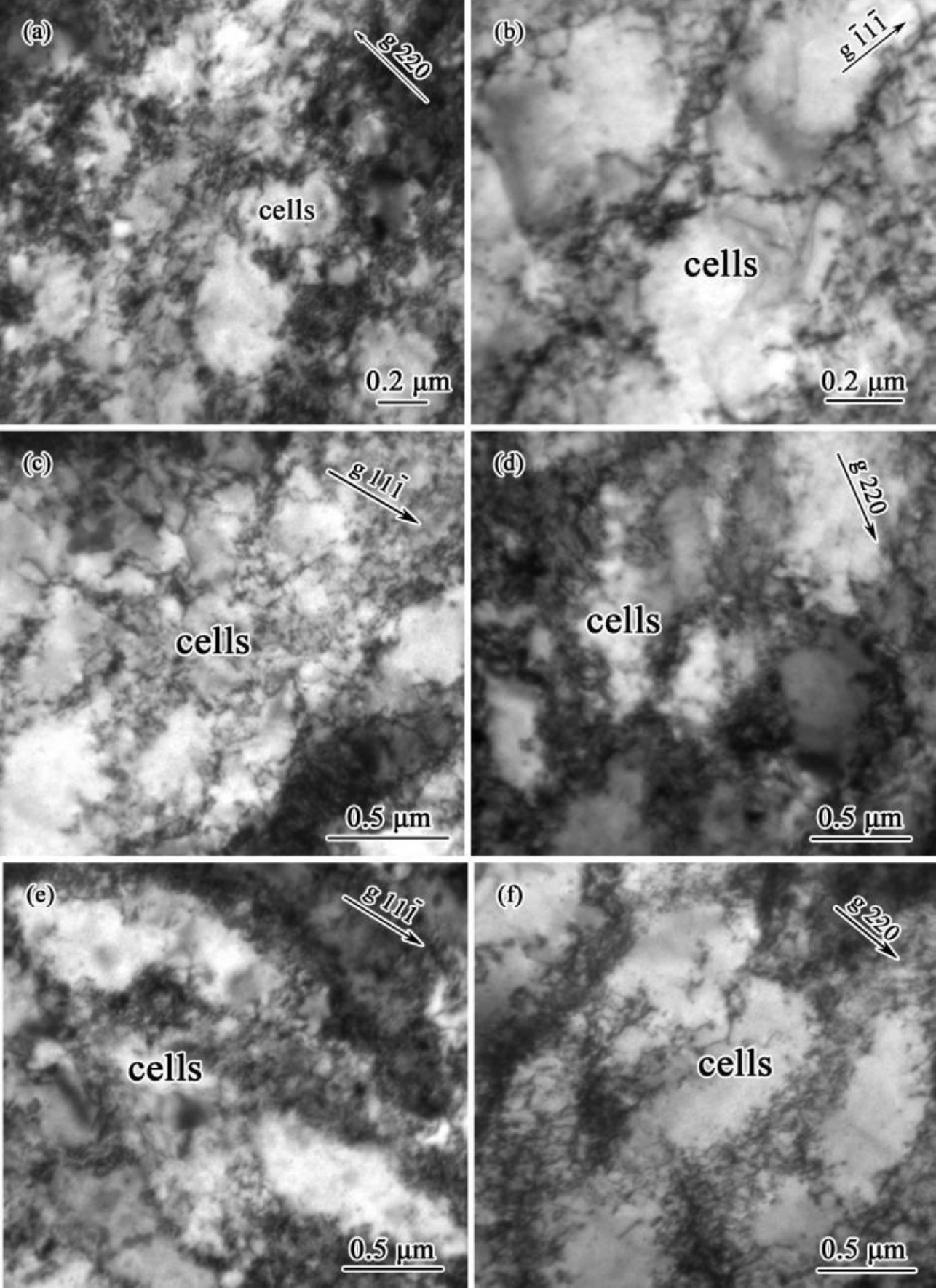}
        \caption{Uniaxial tension.}
        \label{fig:Li2016-4}
    \end{subfigure}
    \hfill
    \begin{subfigure}[t]{0.49\textwidth}
        \centering
        \includegraphics[width=\textwidth]
        {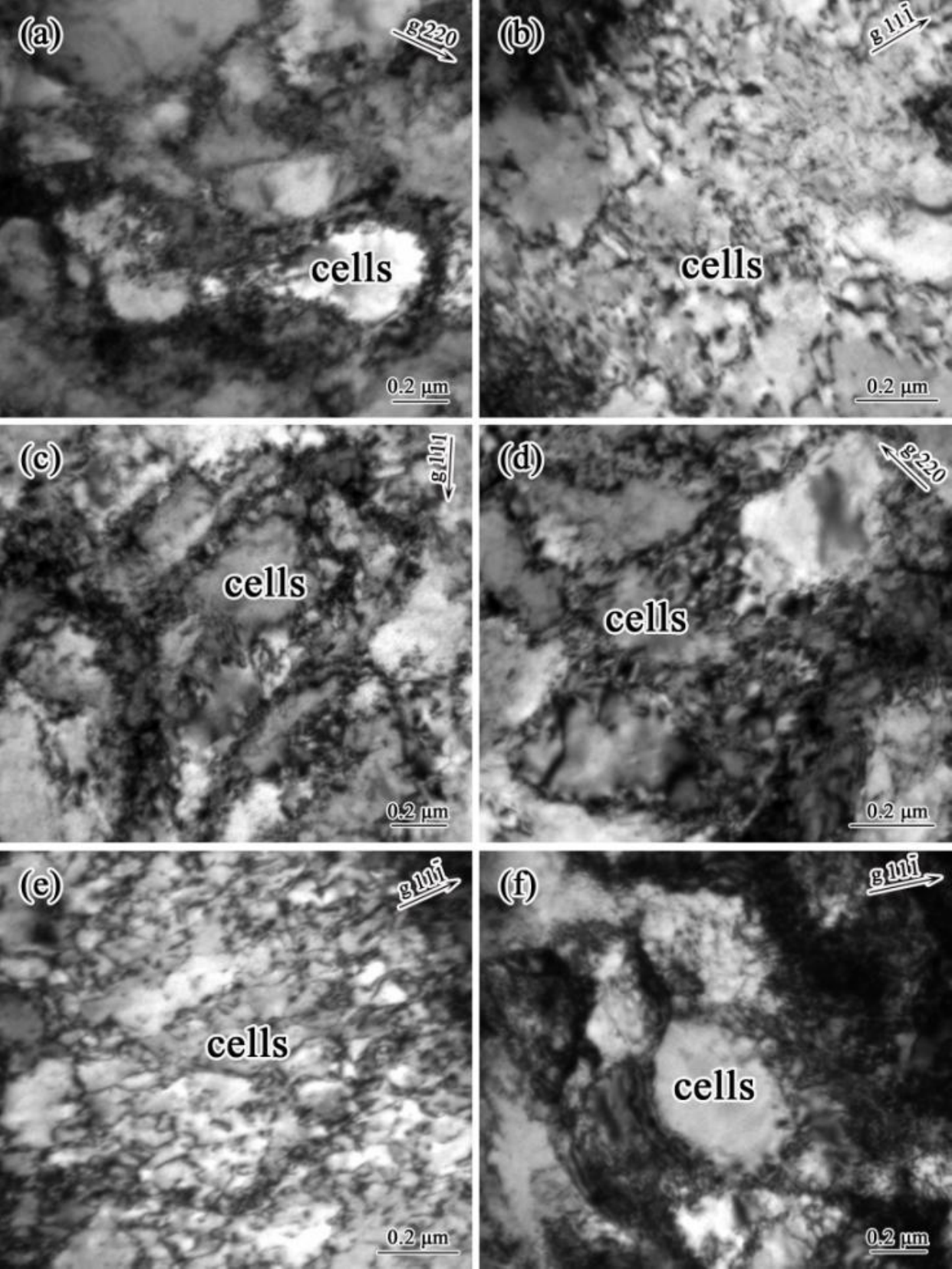}
        \caption{Uniaxial compression.}
        \label{fig:Li2016-5}
    \end{subfigure}
    \caption{TEM micrographs of dislocation cell structures in $[\overline{2}33]$-oriented copper single crystals subjected to monotonic uniaxial tension (\ref{fig:Li2016-4}) and compression (\ref{fig:Li2016-5}), either without prior cyclic deformation (a) or following cyclic plastic deformation to saturation at plastic shear strain amplitudes of (b) $1.3\times10^{-4}$, (c) $3.4\times10^{-4}$, (d) $9.2\times10^{-4}$, (e) $3.5\times10^{-3}$, and (f) $5.3\times10^{-3}$. Adapted from Li et al.~\cite{Li2016}, Figs.~4 and 5, \copyright~2016 by the author, under the Creative Commons Attribution 4.0 International License (\href{https://creativecommons.org/licenses/by/4.0/}{CC BY 4.0}). The two original figures have been combined into a single figure.}    \label{fig:Li2016}
\end{figure}

Plastic deformation of metallic crystals is carried by the nucleation, multiplication and motion of dislocations, but also by their remarkable self-organization into heterogeneous, often hierarchical arrangements.  In metals of medium or high stacking-fault energy, the initially more diffuse dislocation population commonly develops into a network of dislocation-rich walls surrounding relatively dislocation-poor cell interiors.  The transmission electron micrographs in Fig.~\ref{fig:Li2016} illustrate this characteristic morphology in [001]-oriented copper single crystals subjected to tensile and compressive deformation \cite{MughrabiUngarKienleWilkens1986, SzekelyGromaLendvai2002, Li2016}.  The walls carry substantial internal stresses and obstruct subsequent glide, whereas the interiors accommodate comparatively easy slip. The two dislocation populations thus contribute differently to the macroscopic work-hardening response \cite{Mughrabi1983}.  

More recent work underscores that these structures are genuinely \emph{evolving} in time, rather than merely static low-energy arrangements, and that their evolution is sensitive to the loading path \cite{ZhangLiLiuWang2022,WangEtAl2024,ZelenikaEtAl2025}. Cell size and wall spacing evolve with deformation and may exhibit statistical scaling, while the transition between hardening stages is accompanied by pronounced changes in dislocation organization \cite{SzekelyGromaLendvai2002, ZhangLiLiuWang2022}. In situ dark-field X-ray microscopy of bulk aluminum single crystals has followed the appearance and subsequent refinement of tens of thousands of individual cells during tensile deformation, including cell formation at strains as small as one percent \cite{ZelenikaEtAl2025}. Dislocation-cell formation is therefore a prime example of \emph{microstructure evolution in a dissipative material}. 

A classical theory of dislocation cell formation posits that the cells represent an obstacle-free path for dislocation motion between their nucleation at distributed sources and their subsequent collision and \emph{entanglement} at dislocation walls \cite{Clifton1983}. Indeed, moving dislocations from different slip systems interact at short range by forming sessile intersections and junctions that anchor their subsequent motion. This \emph{steric} constraint was noted by Piercy {\it et al.} \cite{piercy:1955}, see also \cite{saimoto:1963}, who observed that, in crystals undergoing plastic deformation by multiple slip, "slip lines of the one system experience difficulty in breaking through the active slip lines of the other one'' \cite[p.~337]{piercy:1955}, and conjectured that this interaction underlies \emph{latent hardening} and the emergence of slip patterns such as \emph{patchy slip}. 

\begin{figure}[htbt]
    \centering
    \includegraphics[width=0.88\textwidth]{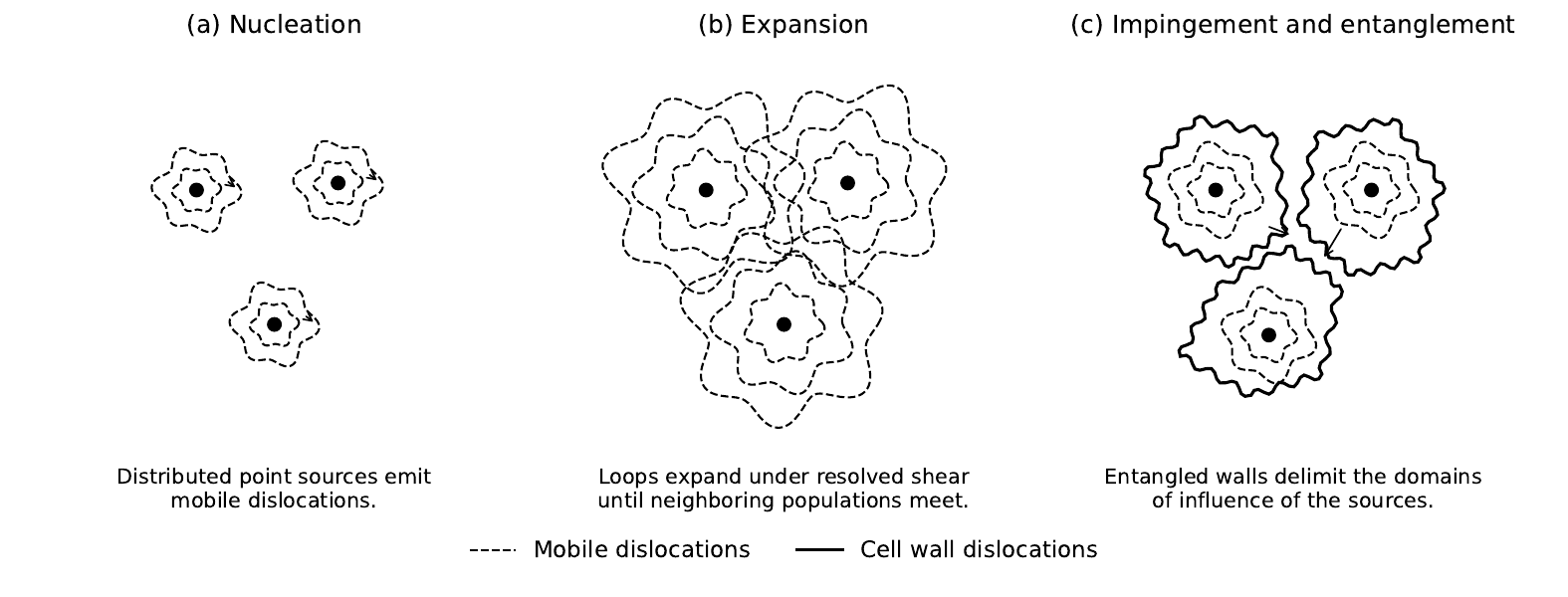}
    \caption{Schematic illustration of the nucleation--expansion--impingement mechanism of dislocation cell formation, inspired by Fig.~11 of Clifton \cite{Clifton1983}, who attributes the illustration to G.I.~Taylor \cite{Taylor1938}. Dislocations nucleate at distributed point sources, expand under the resolved shear stresses, and eventually impinge upon populations emitted by neighboring sources. The resulting entanglement forms dislocation walls and delimits the cell interiors as domains of influence of the sources. Dashed curves indicate mobile dislocations and solid curves indicate wall dislocations.}
    \label{fig:source-cell-mechanism}
\end{figure}

In this geometrical model, the active dislocation sources are spatially distributed and the evolving cells are the corresponding domains of influence. The cell structure evolves by additional sources being activated or deactivated. In an idealized isotropic setting these source domains are akin to Voronoi cells of the active sources. Figure~\ref{fig:source-cell-mechanism} sketches this nucleation--expansion--impingement mechanism, following the interpretation suggested by Fig.~11 of R.J.~Clifton \cite{Clifton1983}. The cellular constructions introduced in this work should be understood in this sense: as idealized, geometrically-confined representations of source-controlled dislocation populations. Furthermore, the tetrahedral and smooth cell generators utilized in analysis are to be read as analytically convenient surrogates for the source-generated cells just described, not literal predictions of the wall morphology. 

In the absence of dislocation self-energy, the local theory is scale-invariant and gives no intrinsic mechanism for selecting a characteristic microstructural size. An intrinsic length scale enters the theory through the core energy of the dislocations, which in a simple line-tension approximation is proportional to their total length. The Burgers vector, whose magnitude is of the order of the lattice parameter, sets the scale of the dislocation content associated with a given plastic distortion. The energy of dislocation walls then competes with microstructural refinement and can give rise to both characteristic microstructural lengths, optimal cell morphologies and specimen-size effects, such as the classical Hall--Petch relation \cite{Hall1951, Petch1953}. 

Past analyses of deformation patterning in ductile single crystals \cite{OrtizRepetto1999, OrtizRepettoStainier2000, AubryOrtiz2003, ContiOrtiz2005} have employed \emph{deformation theory of plasticity}, which assigns an energy to the overall deformation of the crystal rather than following its entire \emph{history} of deformation. Deformation theory of plasticity is appropriate for monotonic, proportional loading, but it does not supply a general evolution theory for arbitrary deformation paths, including unloading, reversal, and nonproportional loading. A general theory of rate-independent evolution is supplied by the stability-and-energy-balance (S\&E) or energetic approach of Mielke and Theil \cite{MielkeTheil2004} (see also \cite{MielkeRoubicek2015}). A standard construction in this approach proceeds by time-incremental minimization \cite{MielkeRoubicek2015}. However, microstructure evolution of necessity entails systems where incremental minimization steps lack attainment. This lack of attainment in turn introduces a \emph{restart problem} \cite{ortiz2026microstructure}: if an incremental infimum is not attained in the class of pure microscopic states, an incremental step may terminate only in a minimizing sequence or a generalized microstructure, and there need be no admissible pure endpoint from which to initiate the next increment. Furthermore, two microscopic realizations having the same relaxed macroscopic endpoint can carry different slip configurations, hardening histories, and costs of subsequent rearrangement. State-by-state incremental relaxation consequently need not preserve the information required to continue tracking the evolution of the system. For evolutionary relaxation in the energetic setting, see \cite{MielkeRoubicekStefanelli2008}. 

Building on earlier variational approaches to complete trajectories \cite{ContiOrtiz2008, MielkeOrtiz2008}, the full-trajectory game-theoretical relaxation method of \cite{ortiz2026microstructure} provides an alternative paradigm more naturally suited to evolving microstructure. The unknown is an \emph{entire rate history}, to which causal reconstruction assigns a state history starting from the prescribed initial condition.  At every time, the realized rate $\mu$ is compared against an independent trial rate $\nu$ while holding the causally reconstructed state fixed. The integral version of these frozen-state comparisons defines a diagonal payoff $\J(\nu;\mu)$, with a pure evolutionary equilibrium satisfying $\J(\mu;\mu)\le \J(\nu;\mu)$ for every admissible competitor $\nu$. Equivalently, equilibria are zeros of a nonnegative diagonal defect measuring the maximum gain from a deviation.  Rather than postulating a sequence of relaxed endpoints, the method relaxes the \emph{complete-path equilibrium principle}: generalized evolutions are limits of pure full histories whose defects vanish.  Its compactness and recovery arguments retain causality, initial data, loading work and dissipation together, and the restart problem is eschewed altogether \cite{ortiz2026microstructure}.  

The purpose of the present paper is to apply this full-trajectory relaxation approach to dislocation-cell formation in ductile single crystals.  We formulate small-strain multislip plasticity directly in terms of the vector of crystallographic slips $\gamma$, retaining the slip-system-specific, rate-independent dissipation $\tau_0 \|\dot\gamma\|_1$.  Displacements are eliminated at every time through elastic minimization.  A \emph{fixed, positive quadradic slip-hardening term} makes the reduced energy uniformly convex on $L^2(\Omega;\R^N)$ and supplies the compactness needed for the analysis. The nonconvex microstructure-inducing element of the model is the no-crossing constraint, requiring a vanishing pairwise Gau{\ss} interaction of suitably resolved dislocation currents over the realized slip history.

The first benchmark result is a direct construction of the \emph{unconstrained} full-trajectory slip game. This case provides a benchmark for the game-theoretical approach against the known convex rate-independent evolution theory \cite{MielkeTheil2004, MielkeRoubicek2015}, or \emph{sanity check}.  The elastic Schur complement yields a bounded, self-adjoint, uniformly positive slip operator.  Extending the linear-growth, measure-valued theory of \cite{ortiz2026microstructure} from Hilbert-norm dissipation to the support function of the crystallographic yield set, or elastic domain, we obtain viscosity full-path approximations, a unique temporal-measure Nash equilibrium, and convergence of temporal Galerkin approximations.  Loading of bounded variation is handled on a fixed completed graph, on which the equilibrium slip history is Lipschitz.

We next impose the Gau{\ss}-zero condition only on \emph{realized} smooth histories: frozen-state competitors remain unrestricted.  With the aid of the explicit cell-confined resolution of dislocation currents, spatially piecewise-constant slip histories generate exactly zero pairwise Gau{\ss} interaction.  Cell averaging, smooth approximation, and tetrahedral generators then provide recovery of \emph{entire trajectories} strongly in $L^2$, preserving the quadratic hardening energy, the full crystallographic slip dissipation, and the bounded-competitor diagonal defect.  A matching lower bound identifies the sequential Gau{\ss}-constrained envelope exactly with the unconstrained hardening defect on bounded full-path classes.  In particular, the unique unconstrained equilibrium is recovered by Gau{\ss}-zero pure almost-equilibrium histories.  Thus, the no-crossing condition has no additional cost after full-trajectory relaxation: in the absence of dislocation self-energy, \emph{cells beat Gau{\ss}}.  

Finally, we incorporate dislocation line tension into the full-trajectory formulation by augmenting the reduced energy with an anisotropic variation of the individual crystallographic slips. The wall measures are compatible with the slip fields and retain the information needed to evaluate hardening and dissipation. The resulting geometrical game is constructed so that at zero line tension it recovers exactly the pure Gau{\ss}-zero game, including its unrestricted frozen-state competitor space. For positive tension we use a Moreau--Yosida regularization of the continuum wall force, and an exact net-jump wall energy with a discrete subgradient for tetrahedral generators. Quantitative defect estimates identify the sequential vanishing-line-tension envelope with the unconstrained hardening defect, provided the tension tends to zero sufficiently fast relative to the respective spatial resolution and the paths satisfy the same variation bounds as in the zero-tension theory. In particular, the unconstrained equilibrium is recovered by positive-tension Gau{\ss}-zero pure almost-equilibria. These results connect the geometrical wall game with the scale-free relaxation, but do not establish finite-tension cell-size selection or extend the static scaling laws of \cite{ContiOrtiz2005} to general loading paths.

Section~\ref{sec:kinematics} derives the reduced slip energy and coercive operator.  Section~\ref{sec:game} develops the temporal-measure diagonal game, its existence and uniqueness theory, and the completed-graph treatment of bounded-variation loads.  Section~\ref{sec:nocross} introduces smooth Gau{\ss}-zero slip histories and the pure game.  Section~\ref{sec:relax} establishes full-trajectory lower bounds and exact recovery for smooth and tetrahedral generators.  Section~\ref{sec:wall-game} introduces the line-tension wall game, establishes its exact zero-tension trace and sequential relaxation, and discusses moving walls and size effects. Section~\ref{sec:discussion} discusses the scope and limitations of the results.

\section{Crystallographic slip and elastic reduction}\label{sec:kinematics}

We first separate the elastic equilibrium problem from the crystallographic slip variables. Keeping the individual slips as the state preserves their hardening energy and rate-independent dissipation after displacement is eliminated; the resulting reduced operator then governs the trajectory game.

\subsection{Crystal plasticity} \label{sec:latent-hardening}

We consider the deformations of a ductile single crystal in the linearized kinematics approximation, see \cite{BishopHill1951, Hill1966} for classical references. The crystal occupies a domain $\Omega \subset \R^3$ and undergoes displacements $u : \Omega \times [0,T] \to \R^3$, displacement gradients $\beta = \nabla u :\Omega \times [0,T] \to \R^{3\times 3}$ and strains $\varepsilon :\Omega \times [0,T] \to \R^{3\times 3}_{\rm sym}$ over a time interval $[0,T]$, where
\begin{equation}
    \varepsilon = \operatorname{sym} \beta = \operatorname{sym} \nabla u := \varepsilon(u).
\end{equation}
Here, and subsequently, $\operatorname{sym}\beta=(\beta+\beta^T)/2$. 

Plastic deformation in single crystals is crystallographic in nature and admits the representation
\begin{equation}\label{eq:gamma}
    {p} 
    = 
    \sum_{i=1}^N \gamma_i \, P_i
    := 
    P\gamma,
    \quad
    P_i 
    := 
    \operatorname{sym}(s_i\otimes m_i),
\end{equation}
where $\gamma_i \in \mathbb{R}$ is the slip strain on slip system $i=1,\dots,N$, $s_i$ and $m_i$ are the slip direction and plane normal corresponding to slip system $i$, respectively, $N$ is the number of slip systems and $\otimes$  denotes the dyadic product of two vectors, $(a\otimes b)_{ij}=a_ib_j$.  The tensors $P_i$ may be linearly dependent. However, this linear dependency causes no degeneracy if positive slip hardening is introduced. Plastic deformation resulting from conservative glide of dislocations is characterized by slip directions contained within the slip plane, and correspondingly does not change the specific volume of the material, i.~e.,
\begin{equation}
    s_i \cdot m_i = 0.
\end{equation}
Examples are the fcc $\{111\}\langle110\rangle$ family or the bcc $\{110\}\langle111\rangle$ and $\{211\}\langle111\rangle$ families tabulated in \cite{ContiOrtiz2005}. Opposite slip senses are signed amplitudes of one system. 

At a given material point and time, the elastic energy density function of the crystal is
\begin{equation} 
    W(\varepsilon,\gamma) =
    \frac{1}{2}\mathbb{C}e:e,
    \quad
    e=\varepsilon-P\gamma,
\end{equation}
where $\mathbb{C}$ are the elastic moduli of the crystal, ${e}$ is the elastic strain and ${p}$ is the plastic strain. We assume throughout that the elasticity tensor $\mathbb C$ is symmetric, bounded, and uniformly positive definite on symmetric matrices. The full free-energy density of the crystal is assumed to be of the form
\begin{equation}\label{eq:free-energy-density}
    f(\varepsilon,\gamma)
    =
    W(\varepsilon,\gamma)+\frac{\mu_0}{2}\|\gamma\|_2^2,
\end{equation}
with hardening modulus $\mu_0>0$. The slip vector $\gamma$, rather than only $p=P\gamma$, is an internal variable of the free energy: when the slip tensors are linearly dependent, two vectors with the same plastic strain may have different hardening energies. The second term represents linear slip hardening and regularizes the model against localization of plastic slip. 

We are additionally concerned with the strong latent hardening associated with jogs and junctions formed at crossings \cite{OrtizRepetto1999, ContiOrtiz2005}. Non-intersection of disjoint closed loops preserves their linking number; it does not by itself force that number to be zero. Zero linking throughout a no-crossing evolution therefore requires unlinked initial loops and nucleation that does not introduce linkage, together with exclusion of crossings and reconnections. The precise geometric restriction used in this paper, introduced in Section~\ref{sec:nocross}, is instead vanishing of a specified pairwise scalar Gau{\ss} interaction of resolved dislocation currents. 

Finally, we endow the crystal with kinetics and dissipation. At every fixed material point and time we specifically assume dissipation density functions of the form
\begin{equation}\label{eq:lh-density}
    \psi_i(\xi_i):= \tau_0 |\xi_i| , \quad i=1,\dots,N, 
\end{equation}
for some $\tau_0 > 0$. The corresponding total dissipation density function is 
\begin{equation}\label{eq:lh-total-density}
    \psi(\xi):= \sum_{i=1}^N \tau_0|\xi_i| = \tau_0 \| \xi \|_1 .
\end{equation}
The functional $\psi$ is finite, continuous, convex, even and positively
one-homogeneous on $\R^N$. Its dual set is the \emph{resolved-shear stress} yield box
\begin{equation}\label{eq:pointwise-yield-set}
    K_\tau
    =\{\tau\in\R^N: |\tau_i|\le\tau_0,\ i=1,\ldots,N\}.
\end{equation}
The correct support-function duality is
\begin{equation}\label{eq:pointwise-duality}
    \psi(\xi)=\sup_{q\in K_\tau} \tau\cdot\xi,
    \quad
    \psi^*=I_{K_\tau}.
\end{equation}
In contrast, the resolved-shear stress admissibility set is
\begin{equation}\label{eq:stress-domain}
    K_\sigma
    =\{\sigma\in\Sym: |P_i:\sigma|\le\tau_0,
                      \ i=1,\ldots,N\}.
\end{equation}
It is closed and convex but unbounded, since $P_i:I=\operatorname{tr}P_i=0$ and hence $\lambda I\in K_\sigma$ for every $\lambda\in\R$. Moreover,
\begin{equation}\label{eq:stress-support-quotient}
    \sup_{\sigma\in K_\sigma}\sigma:P\xi
    =\inf_{\eta\in\R^N:\,P\eta=P\xi}\psi(\eta)
    \le\psi(\xi).
\end{equation}
The inequality can be strict when $P$ has a nontrivial kernel. Thus a stress-space support function would replace the full slip dissipation by an optimal-lift dissipation. No such minimization over lifts is performed in the evolution problem considered in the sequel.

\subsection{Reduced energy} \label{sec:reduced-energy}

Let $\Omega\subset\R^3$ be a bounded Lipschitz domain, with relatively open Dirichlet and Neumann boundaries $\Gamma_D$ and $\Gamma_N$ and $\mathcal H^2(\Gamma_D)>0$, which ensures the Dirichlet Korn inequality. Write
\begin{equation}\label{eq:spaces}
    H=L^2(\Omega;\R^N),\quad
    V=H^1_{\Gamma_D}(\Omega;\R^3),\quad
    (\xi,\eta)_H=\int_\Omega\xi\cdot\eta\,dx.
\end{equation}
In this framework, the linear map $P:H\to L^2(\Omega;\Sym)$ defined in \eqref{eq:gamma} is trivially bounded. Let $g(t)\in H^1(\Omega;\R^3)$ be a prescribed Dirichlet lift and $\ell(t)\in H^1(\Omega;\R^3)^*$ the applied load, possibly defined in terms of body forces and Neumann tractions. We work initially with
\begin{equation}\label{eq:AC-loads}
    g\in W^{1,1}(0,T;H^1(\Omega;\R^3)),\quad
    \ell\in W^{1,1}(0,T;H^1(\Omega;\R^3)^*).
\end{equation}
The completed graph for BV loading is introduced in Section~\ref{subsec:graph}. For $\gamma\in H$, the potential free energy prior to eliminating displacements follows from \eqref{eq:free-energy-density} as
\begin{equation}\label{eq:total-potential}
    F(u,\gamma,t)
    =\frac12\int_\Omega
      \mathbb C(\varepsilon(u)-P\gamma):
      (\varepsilon(u)-P\gamma)\,dx
      +\frac{\mu_0}{2}\|\gamma\|_H^2-\ell(t)(u),
    \quad u\in g(t)+V.
\end{equation}

At fixed slip, elastic equilibrium is a linear variational problem and can be solved before studying evolution. Substitution of its minimizer produces a slip-only energy whose uniform positivity comes directly from hardening. Define bilinear maps on $V$ and $H\times V$ as
\begin{equation}\label{eq:elastic-forms}
    a(v,w)=\int_\Omega\mathbb C\varepsilon(v):\varepsilon(w)\,dx,
    \quad
    b(\gamma,v)=\int_\Omega\mathbb CP\gamma:\varepsilon(v)\,dx.
\end{equation}
By Korn's inequality, $a$ is coercive on $V$. Let $u_0(t)\in g(t)+V$ solve the zero-slip elastic equilibrium equations
\begin{equation}\label{eq:u0}
    a(u_0(t),v)=\ell(t)(v),\quad v\in V,
\end{equation}
and let $w_\gamma\in V$ be the unique solution of
\begin{equation}\label{eq:w-gamma}
    a(w_\gamma,v)=b(\gamma,v),\quad v\in V.
\end{equation}
The map $\gamma\mapsto w_\gamma$ is bounded and linear from $H$ to $V$.
The unique elastic best response at fixed slip is
\begin{equation}\label{eq:u-minimizer}
    u_\gamma(t)=u_0(t)+w_\gamma.
\end{equation}

The preceding elastic response makes it possible to compute the reduced
potential explicitly. We record its operator representation and the coercivity
that will be used throughout the measure-valued analysis.

\begin{proposition}[Reduced hardening energy]\label{prop:reduction}
Minimizing $F$ over displacements $u\in g(t)+V$ defines
${E_0}(\gamma,t)$. It has the form
\begin{equation}\label{eq:F-reduced}
    {E_0}(\gamma,t)
    =\frac12(S\gamma,\gamma)_H-(h(t),\gamma)_H+c(t),
\end{equation}
where
\begin{equation}\label{eq:S-h}
    S\gamma=P^*\mathbb C(P\gamma-\varepsilon(w_\gamma))+\mu_0\gamma,\quad
    h(t)=P^*\mathbb C\varepsilon(u_0(t)),
\end{equation}
and
\begin{equation}
    c(t)=\frac12a(u_0(t),u_0(t))-\ell(t)(u_0(t)).
\end{equation}
The operator $S\in\mathcal L(H)$ is self-adjoint and
\begin{equation}\label{eq:S-coercive}
    (S\gamma,\gamma)_H\ge\mu_0\|\gamma\|_H^2 ,
    \quad\forall\gamma\in H.
\end{equation}
For loads satisfying \eqref{eq:AC-loads}, it follows that $h\in W^{1,1}(0,T;H)$ and $c\in W^{1,1}(0,T)$. The variational derivative is
\begin{equation}\label{eq:driving-stress}
    D_\gamma{E_0}(\gamma,t)=S\gamma-h(t)
    =\mu_0\gamma-P^*\sigma_\gamma(t),\quad
    \sigma_\gamma=\mathbb C(\varepsilon(u_\gamma)-P\gamma).
\end{equation}
\end{proposition}

\begin{proof}
Strict convexity of $F$ in $u$ gives \eqref{eq:u-minimizer}. Expansion at $u_0+w_\gamma$, followed by the two equilibrium identities, gives \eqref{eq:F-reduced}--\eqref{eq:S-h}. Orthogonality of $P\gamma-\varepsilon(w_\gamma)$ to all $\varepsilon(v)$, $v\in V$, gives
\begin{equation}\label{eq:Schur-identity}
    (S\gamma,\eta)_H
    =\int_\Omega\mathbb C
      (P\gamma-\varepsilon(w_\gamma)):
      (P\eta-\varepsilon(w_\eta))\,dx
      +\mu_0(\gamma,\eta)_H.
\end{equation}
Symmetry and \eqref{eq:S-coercive} follow. Bounded linear dependence of $u_0(t)$ on $g(t),\ell(t)$ establishes the asserted regularity. Differentiation of the minimized potential yields \eqref{eq:driving-stress}.
\end{proof}

The inconsequential scalar $c(t)$ will be omitted from the diagonal game. We set
\begin{equation}\label{eq:reduced-energy}
    E(\gamma,t):={E_0}(\gamma,t)-c(t)
    =\frac12(S\gamma,\gamma)_H-(h(t),\gamma)_H.
\end{equation}
Restoring $c(t)$ in physical work balances is immediate. 

\section{The unconstrained full-trajectory slip game}\label{sec:game}

In order to establish a benchmark for the subsequent relaxation analysis, we begin by considering the problem that results from suppressing the no-crossing constraint. This limiting case reduces to a standard convex-evolution problem of the type previously studied in \cite{MielkeTheil2004, DalMasoDeSimoneMora2006}. The diagonal Nash formulation used here follows instead the game-theoretical formulation of evolutionary problems in \cite[Section~4.2]{ortiz2026microstructure}, which aims specifically to characterize evolving microstructures through full-path relaxation. In particular, we follow the temporal-measure construction of \cite[Section~4.2]{ortiz2026microstructure}, retaining the exact centered quadratic chain rule. However, in the present case of single-crystal plasticity the dissipation functional differs from that considered in \cite[Section~4.2]{ortiz2026microstructure}, which requires a slight adjustment of the analysis.

\subsection{Completed graphs of BV loading}\label{subsec:graph}

General BV prescribed data are handled by fixing a completed loading graph before making the Nash comparison. Graph parametrizations are standard in the analysis of jumps in rate-independent evolution \cite{MielkeRossiSavare2016}. Here, the loading graph is fixed in advance and is not itself selected by an evolution principle. Suppose $g$ and $\ell$ are right-continuous and BV in the spaces of
\eqref{eq:AC-loads}. Set
\begin{equation}\label{eq:variation-clock}
    \Lambda=|D_tg|_{H^1}+|D_t\ell|_{(H^1)^*},\quad
    \alpha(t)=t+\Lambda((0,t]),\quad \Theta=\alpha(T).
\end{equation}
Here, $|D_tg|$ and $|D_t\ell|$ denote the Stieltjes variation measures determined by increments on $(s,t]\subset(0,T]$ of the right-continuous paths. They have no atom at $0$, so $\alpha(0)=0$, but include any terminal jump at $T$, unlike distributional variation measures restricted to $(0,T)$. At each jump time $s\in(0,T]$, the interval $[\alpha(s-),\alpha(s)]$, of length $\Lambda(\{s\})$, is inserted, where $\alpha(s-)=s+\Lambda((0,s))$. The lifted loads interpolate linearly from $(g(s-),\ell(s-))$ to $(g(s),\ell(s))$ on this interval.
The fixed graph completion produces Lipschitz lifts $g^\sharp,\ell^\sharp:[0,\Theta]\to H^1\times(H^1)^*$ and a continuous, nondecreasing time map $t:[0,\Theta]\to[0,T]$. Since \eqref{eq:u0} depends linearly and continuously on the loads, its solution $u_0^{\sharp}$ and the reduced forcing
\begin{equation}\label{eq:graph-h}
    h^\sharp(\vartheta)=P^*\mathbb C\varepsilon(u_0^{\sharp}(\vartheta))
\end{equation}
are Lipschitz in $H$. Thus the graph-completed problem has a fixed bounded interval $[0,\Theta]$ and the regularity needed below. Its physical-time right-continuous representative is $\gamma^{\rm ph}(t)=\gamma(\alpha(t))$. Loading jumps and the work spent along their inserted segments are retained through this convention. In the sequel, we omit the $\sharp$ and use $\vartheta$ for graph time, with a dot denoting differentiation with respect to $\vartheta$.

\subsection{Temporal measures, causal reconstruction and payoff}

The game compares complete rate measures at the state generated by the realized history. We use a right-continuous causal reconstruction and its midpoint value at jumps, consistent with the BV chain-rule setting \cite{MoreauValadier1987, AmbrosioFuscoPallara2000}.

Fix $\gamma_0\in H$. The resulting game is tacitly indexed by this prescribed initial value. In Sections~\ref{sec:nocross}--\ref{sec:relax}, every pure generator is evaluated with its own actual initial slip $\gamma_n(0)$. These values must converge to the target $\gamma_0$. Define the spaces of slip and slip-rate evolutions as
\begin{equation}\label{eq:BV-measure-spaces}
    \X=\{\gamma\in\BV_{\rm rc}([0,\Theta];H):
             \gamma(0-)=\gamma_0\},\quad
    \Y=\M([0,\Theta];H) ,
\end{equation}
respectively. In particular, $\Y$ is the space of finite $H$-valued Radon measures with finite $H$-total variation. Such measures are weak-star dual to continuous $H$-valued tests and their bounded balls are weak-star sequentially compact, since $H$ is separable and reflexive. For $\mu\in \Y$ define the \emph{causal} reconstruction operator $R:\Y\to\X$ by
\begin{equation}\label{eq:causal}
    R\mu(\vartheta)=\gamma_0+\mu([0,\vartheta]),\quad
    R\mu(0-)=\gamma_0,\quad D_\vartheta R\mu=\mu.
\end{equation}
As in \cite{ortiz2026microstructure}, operator application precedes time evaluation: $R\mu(\vartheta):=(R\mu)(\vartheta)$. Here, $D_\vartheta R\mu$ denotes the Stieltjes derivative on the closed interval $[0,\Theta]$, with the prescribed pre-initial value $R\mu(0-)=\gamma_0$. In particular, $\mu(\{0\})=R\mu(0)-\gamma_0$ and $\mu(\{\Theta\})=R\mu(\Theta)-R\mu(\Theta-)$, so atoms at both endpoints are included. For an atom of $\mu$, define
\begin{equation}\label{eq:centered}
    \widehat{R\mu}(\vartheta)
    =\frac12\bigl(R\mu(\vartheta-)
                      +R\mu(\vartheta)\bigr).
\end{equation}
At non-atomic times this agrees with $R\mu$.

The spatial slip dissipation is the convex, positively one-homogeneous functional
\begin{equation}\label{eq:R-def}
    \Psi(\xi)=\int_\Omega\psi(\xi(x))\,dx
            =\tau_0\int_\Omega\sum_{i=1}^N|\xi_i(x)|\,dx,
    \quad \xi\in H.
\end{equation}
It is finite and continuous on $H$, but is not equivalent to the $L^2$ norm. Its dual yield set, in the \emph{same Hilbert space} $H$, is the closed, convex, bounded set
\begin{equation}\label{eq:yield-set}
    K=\{\tau\in H \,:\, 
    |\tau_i(x)|\le\tau_0, \text{ for a.e. } x\in\Omega,
    \ i=1,\ldots,N\}.
\end{equation}
Consequently,
\begin{equation}\label{eq:spatial-duality}
    \Psi(\xi)=\sup_{\tau\in K}(\tau,\xi)_H,
    \quad \Psi^*=I_K.
\end{equation}
We write $P_K:H\to K$ for the metric projection, which acts by pointwise clipping of each slip-force component to $[-\tau_0,\tau_0]$. 

If $\mu=v_\mu|\mu|_H$ is the polar decomposition, the full crystallographic
temporal-measure dissipation is
\begin{equation}\label{eq:measure-dissipation}
    {\D}(\mu;A)
    =\int_A\Psi\bigl(v_\mu(\vartheta)\bigr)\,d|\mu|_H(\vartheta),
    \quad A\subset[0,\Theta]\text{ Borel}.
\end{equation}
In particular, for $\mu=v\,d\vartheta$, the dissipation is $\int_0^\Theta\Psi(v(\vartheta))\,d\vartheta$. Convexity and one-homogeneity make ${\D}$ additive on disjoint Borel sets and lower semicontinuous under weak-star convergence of bounded $H$-variation measures. Note that a bound on ${\D}$ alone does not bound $|\mu|_H$, because $\Psi$ is an $L^1$ spatial norm. The stronger temporal $H$-variation bounds required for the direct method will follow from hardening and the loading regularity.

\begin{definition}[Completed diagonal slip game]\label{def:game}
For realized rate $\mu\in \Y$ and independent competitor $\nu\in \Y$, put
\begin{equation}\label{eq:payoff}
    \J(\nu;\mu)
    ={\D}(\nu;[0,\Theta])
       +\int_{[0,\Theta]}
       \bigl(S\widehat{R\mu}(\vartheta)-h(\vartheta),
             d\nu(\vartheta)\bigr)_H.
\end{equation}
The integral is the polar pairing with the bounded Borel field $S\widehat{R\mu}-h$. A rate $\mu$ is a \emph{diagonal Nash equilibrium} if
\begin{equation}\label{eq:Nash}
    \J(\mu;\mu)\le \J(\nu;\mu)\quad\text{for every }\nu\in \Y.
\end{equation}
We regard defects as functionals of the realized rate, with the prescribed pre-initial state understood as a parameter. For $\mu\in\Y$, the unrestricted defect is
\begin{equation}\label{eq:unrestricted-defect}
    \I(\mu)=\sup_{\nu\in \Y}\{\J(\mu;\mu)-\J(\nu;\mu)\}.
\end{equation}
\end{definition}

Only the realized rate in the second argument generates the state through \eqref{eq:causal}; a competitor is not independently required to generate a physical path. Neither competitors nor the Nash payoff carry the Gau{\ss} constraint imposed later on pure realized histories.

The centered reconstruction is also what makes the quadratic energy change exact at temporal atoms. The next identity links the diagonal payoff to stored energy, loading work, and the full crystallographic dissipation.

\begin{lemma}[Chain rule and diagonal identity]\label{lem:chain} For every $\mu\in \Y$ and $0\le\vartheta\le\Theta$,
\begin{equation}\label{eq:BV-chain}
    \int_{[0,\vartheta]}
       (S\widehat{R\mu},d\mu)_H
    =\frac12(SR\mu(\vartheta),R\mu(\vartheta))_H
       -\frac12(S\gamma_0,\gamma_0)_H.
\end{equation}
If $h\in W^{1,1}(0,\Theta;H)$, then
\begin{equation}\label{eq:diag-energy}
    \J_{[0,\vartheta]}(\mu;\mu)
    =E(R\mu(\vartheta),\vartheta)-E(\gamma_0,0)
    +{\D}(\mu;[0,\vartheta])
    +\int_0^\vartheta
    (\dot h(r),R\mu(r))_H\,dr.
\end{equation}
\end{lemma}
\begin{proof}
Apply the exact quadratic chain rule for Hilbert-valued BV maps with the centered representative \eqref{eq:centered}; at an atom $a$ the quadratic increment is $(S(\gamma_-+a/2),a)_H$. Integration by parts against the continuous absolutely continuous forcing gives
\begin{equation}\label{eq:work-integration}
    \int_{[0,\vartheta]}(h,d\mu)_H
       =(h(\vartheta),R\mu(\vartheta))_H
         -(h(0),\gamma_0)_H
         -\int_0^\vartheta(\dot h,R\mu)_H\,dr.
\end{equation}
Combining the identities proves \eqref{eq:diag-energy}. No rate density and no separate jump-energy correction are assumed.
\end{proof}

\subsection{Frozen-state residual and bounded defects}

An unrestricted frozen-state comparison can have infinite defect whenever the
driving force leaves the yield set. Restricting the total variation of
competitors instead leads to a finite residual expressed by Hilbert-space
projection, closely related to the convex geometry of sweeping processes
\cite{Moreau1977}.

Define the crystallographic yield-violation residual
\begin{equation}\label{eq:Q}
    \Q(\mu)=\sup_{0\le\vartheta\le\Theta}
          \dist_H\bigl(h(\vartheta)-S\widehat{R\mu}(\vartheta),K\bigr).
\end{equation}
At temporal jumps the choice of centered representative matches the frozen
payoff. For a fixed competitor budget $M>0$ and $\mu\in\Y$, define
\begin{equation}\label{eq:bounded-defect}
    \I_M(\mu)=\sup_{\nu\in \Y,\ |\nu|_H([0,\Theta])\le M}
                   \{\J(\mu;\mu)-\J(\nu;\mu)\}.
\end{equation}

Support-function duality turns the budget on competitors into an exact
formula for the defect. In particular, if the budget exceeds the variation of
the realized rate, a zero bounded defect already detects full equilibrium.

\begin{lemma}[Exact bounded-defect formula]\label{lem:bounded-defect}
For every $\mu\in\Y$ and $M>0$,
\begin{equation}\label{eq:bounded-identity}
    \I_M(\mu)=\J(\mu;\mu)+M \Q(\mu).
\end{equation}
If $|\mu|_H([0,\Theta])\le A<M$, then
\begin{equation}\label{eq:budget-coercivity}
    \I_M(\mu)\ge(M-A)\Q(\mu)\ge0,
\end{equation}
and $\I_M(\mu)=0$ is equivalent to $\I(\mu)=0$.
\end{lemma}
\begin{proof}
For $f\in H$, support-function duality gives
\begin{equation}\label{eq:inf-support}
    \inf_{\|v\|_H\le1}\{\Psi(v)-(f,v)_H\}
             =-\dist_H(f,K).
\end{equation}
The polar decomposition of arbitrary trial measures yields the lower bound
$\J(\nu;\mu)\ge-|\nu|_H \Q(\mu)$. Conversely, a point-mass trial at a time
arbitrarily close to the supremum, with an appropriate $H$-unit direction,
attains the corresponding infimum up to an arbitrarily small error.
This proves \eqref{eq:bounded-identity}. Applying the same bound to the
realized rate yields \eqref{eq:budget-coercivity}. If the bounded defect
vanishes, $\Q(\mu)=0$ and then $\J(\mu;\mu)=0$. All trial payoffs are
nonnegative, which gives the unrestricted Nash inequality. The converse is
immediate.
\end{proof}

The equilibrium condition can be stated without comparing individual trial
measures: the frozen driving force must remain in the yield set and saturate
the support function along the realized rate. This is the content of the next
criterion.

\begin{lemma}[Yield condition and complementarity]\label{lem:flow}
A rate $\mu\in \Y$ satisfies \eqref{eq:Nash} if and only if, with
$f_\mu=h-S\widehat{R\mu}$,
\begin{equation}\label{eq:measure-flow}
    f_\mu(\vartheta)\in K\quad(0\le\vartheta\le\Theta),\quad
    (f_\mu,v_\mu)_H=\Psi(v_\mu)
       \quad|\mu|_H\text{-a.e.}
\end{equation}
For every Borel set $A\subset[0,\Theta]$ this implies
$\J_A(\mu;\mu)=0$. In particular, \eqref{eq:diag-energy} with zero
left-hand side gives the exact work identity along the entire path.
\end{lemma}
\begin{proof}
If $f_\mu\notin K$ at a time, \eqref{eq:inf-support} produces arbitrarily
negative point-mass trial payoffs, contradicting \eqref{eq:Nash}. With
$f_\mu\in K$, every trial payoff is nonnegative. The zero competitor then
forces $\J(\mu;\mu)=0$, and the nonnegative polar integrand must vanish
$|\mu|_H$-almost everywhere. Conversely these two conditions make the realized
payoff zero and every trial payoff nonnegative. Restriction to Borel subsets
preserves the equality.
\end{proof}

\subsection{Viscous full-trajectory best responses}\label{subsec:viscosity}

The next argument is the support-function analogue of
\cite[Lemma~4.6]{ortiz2026microstructure}. Quadratic viscous regularization
also features in the wider rate-independent literature
\cite{EfendievMielke2006,MielkeRossiSavare2016}. Here, no incremental problem
is introduced: the viscous flow is obtained from a single full-path defect.
For $\varepsilon>0$ define on $L^2(0,\Theta;H)$
\begin{equation}\label{eq:viscous-D}
    \D_\varepsilon(v)
        =\int_0^\Theta\left(\Psi(v(r))
                      +\frac\varepsilon2\|v(r)\|_H^2\right)dr.
\end{equation}
Given $v$, write
\begin{equation}\label{eq:viscous-recon}
    Rv(r)=\gamma_0+\int_0^r v(s)\,ds,\quad
    F_v(r)=SRv(r)-h(r).
\end{equation}
Both the frozen viscous payoff and its diagonal defect act on rate densities in $L^2(0,\Theta;H)$, with the state reconstructed by \eqref{eq:viscous-recon}. Define
\begin{equation}\label{eq:viscous-game}
    \begin{aligned}
        \J_\varepsilon(w;v)
          &=\D_\varepsilon(w)+\int_0^\Theta(F_v(r),w(r))_H\,dr,\\
        \I_\varepsilon(v)
          &=\J_\varepsilon(v;v)-\inf_{w\in L^2(0,\Theta;H)}\J_\varepsilon(w;v).
    \end{aligned}
\end{equation}

The viscous defect has an exact convex representation. Minimizing it over
whole trajectories in rate coordinates, and then comparing the minimizing rate with its frozen best
response, yields a genuine diagonal equilibrium.

\begin{lemma}[Exact viscous diagonal equilibrium]\label{lem:viscous}
For every $\varepsilon>0$, $\I_\varepsilon$ has a unique minimizing rate
$v_\varepsilon\in L^2(0,\Theta;H)$, with reconstructed trajectory $\gamma_\varepsilon=Rv_\varepsilon$, and
\begin{equation}\label{eq:viscous-zero}
    \I_\varepsilon(v_\varepsilon)=0.
\end{equation}
The minimizing trajectory solves
\begin{equation}\label{eq:viscous-inclusion}
    0\in\partial\Psi(v_\varepsilon(r))
          +\varepsilon v_\varepsilon(r)
          +S\gamma_\varepsilon(r)-h(r)
    \quad\text{for a.e. }r,
\end{equation}
where $\gamma_\varepsilon=Rv_\varepsilon$. Equivalently,
\begin{equation}\label{eq:viscous-projection}
    h-S\gamma_\varepsilon-P_K(h-S\gamma_\varepsilon)
       =\varepsilon v_\varepsilon.
\end{equation}
\end{lemma}
\begin{proof}
The conjugate of $\Psi+\varepsilon\|\cdot\|_H^2/2$ is
$\dist_H(\cdot,K)^2/(2\varepsilon)$. Completing the causal quadratic term
gives the exact full-path identity
\begin{equation}\label{eq:viscous-defect-expression}
    \begin{aligned}
        \I_\varepsilon(v)
          ={}&\D_\varepsilon(v)
             +\frac12\left(S\int_0^\Theta v\,dr,
                                  \int_0^\Theta v\,dr\right)_H\\
             &+\int_0^\Theta(S\gamma_0-h(r),v(r))_H\,dr
               +\frac1{2\varepsilon}\int_0^\Theta
                       \dist_H(h-SRv,K)^2\,dr.
    \end{aligned}
\end{equation}
As a function of the rate coordinate $v$, this expression is weakly lower semicontinuous and $\varepsilon$-strongly convex on
$L^2(0,\Theta;H)$; its quadratic viscosity also makes it coercive. Let
$v_\varepsilon$ be the rate of its unique minimizing trajectory. Let $b_\varepsilon$ denote the
unique frozen viscous best response, characterized by
\begin{equation}\label{eq:best-response}
    -F_{v_\varepsilon}\in
       \partial\D_\varepsilon(b_\varepsilon).
\end{equation}
The Fermat condition in rate coordinates for \eqref{eq:viscous-defect-expression} provides
$\zeta_\varepsilon\in\partial\D_\varepsilon(v_\varepsilon)$ with
\begin{equation}\label{eq:fermat}
    0=\zeta_\varepsilon+F_{v_\varepsilon}
             +\K^*S(v_\varepsilon-b_\varepsilon),
\end{equation}
where $(\K v)(r)=\int_0^r v(s)\,ds$. Pairing with
$z=v_\varepsilon-b_\varepsilon$ and using strong monotonicity of
$\partial\D_\varepsilon$ gives
\begin{equation}\label{eq:viscous-monotonicity}
    0\ge\varepsilon\|z\|_{L^2(0,\Theta;H)}^2
       +\int_0^\Theta(S\K z,z)_H\,dr
     =\varepsilon\|z\|_{L^2(0,\Theta;H)}^2
       +\frac12(S\K z(\Theta),\K z(\Theta))_H.
\end{equation}
Hence, $z=0$. The minimized defect is zero and the frozen best-response
condition is \eqref{eq:viscous-inclusion}. The resolvent identity for the
support function of $K$ yields \eqref{eq:viscous-projection}.
\end{proof}

To pass to zero viscosity, the rates must be controlled independently of the
viscous coefficient. The uniform positivity furnished by hardening gives the
required estimate through the distance of the driving force to the yield set.

\begin{lemma}[Hardening projection estimate]\label{lem:estimate}
Assume $h\in W^{1,1}(0,\Theta;H)$ and the initial yield condition
\begin{equation}\label{eq:initial-stability}
    h(0)-S\gamma_0\in K.
\end{equation}
Set $f_\varepsilon=h-S\gamma_\varepsilon$ and
$r_\varepsilon=\dist_H(f_\varepsilon,K)$. Then
\begin{equation}\label{eq:residual-differential}
    \frac12\frac{d}{d\vartheta}r_\varepsilon^2
       \le r_\varepsilon\|\dot h\|_H
               -\frac{\mu_0}{\varepsilon}r_\varepsilon^2
        \quad\text{a.e. on }(0,\Theta),
\end{equation}
\begin{equation}\label{eq:projection-bound}
    r_\varepsilon(\vartheta)
      \le\int_0^\vartheta
             e^{-\mu_0(\vartheta-s)/\varepsilon}
                 \|\dot h(s)\|_H\,ds,
\end{equation}
and
\begin{equation}\label{eq:rate-bound}
    \|v_\varepsilon(\vartheta)\|_H
       \le\frac1\varepsilon\int_0^\vartheta
            e^{-\mu_0(\vartheta-s)/\varepsilon}
               \|\dot h(s)\|_H\,ds.
\end{equation}
In particular,
\begin{equation}\label{eq:uniform-rate}
    \int_0^\Theta\|v_\varepsilon\|_H\,d\vartheta
       \le\frac1{\mu_0}\|\dot h\|_{L^1(0,\Theta;H)},\quad
    \|r_\varepsilon\|_{L^\infty(0,\Theta)}\to0.
\end{equation}
The family $v_\varepsilon$ is uniformly integrable in $L^1(0,\Theta;H)$.
If $h$ is Lipschitz, then
\begin{equation}\label{eq:uniform-lip}
    \|v_\varepsilon\|_{L^\infty(0,\Theta;H)}
         \le\frac{\Lip(h;H)}{\mu_0}.
\end{equation}
\end{lemma}
\begin{proof}
The squared distance to a closed convex set is continuously Fr\'echet
differentiable on $H$, with gradient $f-P_Kf$. By
\eqref{eq:viscous-projection}, this gradient at $f_\varepsilon$ equals
$\varepsilon v_\varepsilon$. Hence, 
\begin{equation}\label{eq:distance-deriv}
        \frac12\frac{d}{d\vartheta}r_\varepsilon^2
        =(f_\varepsilon-P_Kf_\varepsilon,
                                \dot h-Sv_\varepsilon)_H
        \le r_\varepsilon\|\dot h\|_H
                       -\varepsilon(Sv_\varepsilon,v_\varepsilon)_H.
\end{equation}
Use \eqref{eq:S-coercive} and
$r_\varepsilon=\varepsilon\|v_\varepsilon\|_H$ to obtain
\eqref{eq:residual-differential}. The initial condition gives
$r_\varepsilon(0)=0$, so scalar comparison proves
\eqref{eq:projection-bound}--\eqref{eq:rate-bound}. Integrating the
positive convolution kernel gives the first bound of
\eqref{eq:uniform-rate}. The supremum of \eqref{eq:projection-bound}
tends to zero by absolute continuity of the integral of $\|\dot h\|_H$.
The kernels $\varepsilon^{-1}e^{-\mu_0 s/\varepsilon}\mathbf1_{s\ge0}$
form, up to the constant factor $1/\mu_0$, a one-sided approximate
identity in $L^1$. The upper envelopes in \eqref{eq:rate-bound} are thus
uniformly integrable, as are the $v_\varepsilon$. The Lipschitz case follows
by integrating the exponential explicitly.
\end{proof}

\subsection{Direct existence, uniqueness and temporal approximation}\label{subsec:existence}

The viscous zero-defect paths and projection bounds now allow a direct limit in
the temporal-measure game. This approach is different from the incremental
energetic constructions of rate-independent evolution
\cite{MielkeTheil2004,MielkeRoubicek2015}: the limit is taken over complete
histories, and hardening also gives uniqueness among all temporal measures.

\begin{theorem}[Full-trajectory hardening slip evolution]\label{thm:existence}
Let $\mu_0>0$, $h\in W^{1,1}(0,\Theta;H)$ and assume the initial yield
condition \eqref{eq:initial-stability}. The measure diagonal game
\eqref{eq:Nash} admits exactly one equilibrium $\mu^*\in \Y$.
It is absolutely continuous in graph time:
\begin{equation}\label{eq:regular-solution}
    \mu^*=v^*(\vartheta)\,d\vartheta,\quad
    \gamma^*=\gamma_0+\int_0^{\vartheta}v^*(s)\,ds
          \in W^{1,1}(0,\Theta;H),
\end{equation}
and it satisfies, almost everywhere,
\begin{equation}\label{eq:flow-inclusion}
    0\in\partial\Psi(v^*(\vartheta))
               +S\gamma^*(\vartheta)-h(\vartheta).
\end{equation}
For every $\vartheta\in[0,\Theta]$,
\begin{equation}\label{eq:balance-from-game}
    E(\gamma^*(\vartheta),\vartheta)
       +\int_0^{\vartheta}\Psi(v^*(r))\,dr
      =E(\gamma_0,0)
          -\int_0^{\vartheta}(\dot h(r),\gamma^*(r))_H\,dr.
\end{equation}
If $h$ is Lipschitz, then
\begin{equation}\label{eq:solution-lip}
    \gamma^*\in W^{1,\infty}(0,\Theta;H),\quad
    \|\dot\gamma^*\|_{L^\infty(0,\Theta;H)}
        \le\frac{\Lip(h;H)}{\mu_0}.
\end{equation}
No spatial regularity stronger than $L^2$ is asserted.
\end{theorem}
\begin{proof}
\emph{Construction from complete viscous paths.}
Lemmas~\ref{lem:viscous} and \ref{lem:estimate} give exact viscous
full-trajectory equilibria with uniformly bounded $L^1$ rates and a uniformly
integrable family. The vector-valued Dunford--Pettis criterion applies to the strongly
measurable Bochner rates $v_\varepsilon$: they are uniformly integrable in
$L^1(0,\Theta;H)$, and for each measurable $B\subset(0,\Theta)$ the set
$\{\int_B v_\varepsilon\,d\vartheta\}_\varepsilon$ is bounded by the uniform
$L^1$ estimate and hence relatively weakly compact in the reflexive space
$H$. Thus $\{v_\varepsilon\}$ is relatively weakly compact in
$L^1(0,\Theta;H)$, and we may extract a subsequence such that
\begin{equation}\label{eq:weak-rates}
    \begin{aligned}
        v_\varepsilon &\rightharpoonup v^* ,
            &&\text{weakly in }L^1(0,\Theta;H),\\
        \gamma_\varepsilon(\vartheta)
            &\rightharpoonup \gamma_0+\int_0^\vartheta v^*(s)\,ds ,
            &&\text{weakly in }H\quad\text{for each }\vartheta\in[0,\Theta].
    \end{aligned}
\end{equation}
The second convergence follows from the first because
$v\mapsto\int_0^\vartheta v(s)\,ds$ is a bounded linear map from
$L^1(0,\Theta;H)$ to $H$ for every fixed $\vartheta$.
Define $\gamma^*$ by the latter integral and $\mu^*=v^*d\vartheta$.

The projection estimate gives
$\Q(v_\varepsilon d\vartheta)=\|r_\varepsilon\|_{L^\infty}\to0$.
For each fixed $\vartheta$, the boundedness of $S$ and
\eqref{eq:weak-rates} give weak convergence of
$h(\vartheta)-S\gamma_\varepsilon(\vartheta)$; weak lower
semicontinuity of distance to the closed convex set $K$ then implies
\begin{equation}\label{eq:limit-yield}
    h(\vartheta)-S\gamma^*(\vartheta)\in K
          \quad\text{for every }\vartheta\in[0,\Theta].
\end{equation}
The viscous equality, tested against $v_\varepsilon$, gives
\begin{equation}\label{eq:viscous-diagonal}
    \J(v_\varepsilon d\vartheta;v_\varepsilon d\vartheta)
           =-\varepsilon\|v_\varepsilon\|_{L^2(0,\Theta;H)}^2,
\end{equation}
and
\begin{equation}\label{eq:vanishing-viscous-work}
    0\le\varepsilon\|v_\varepsilon\|_{L^2}^2
       \le\|r_\varepsilon\|_{L^\infty}
                   \|v_\varepsilon\|_{L^1}\to0.
\end{equation}
For an absolutely continuous rate $v$, the diagonal chain rule reads
\begin{equation}\label{eq:Volterra-diagonal}
    \J(vd\vartheta;vd\vartheta)
    =\int_0^\Theta\Psi(v)\,d\vartheta
    +\frac12\left(S\int_0^\Theta v,\int_0^\Theta v\right)_H
    +\int_0^\Theta(S\gamma_0-h(\vartheta),v(\vartheta))_H \,d\vartheta.
\end{equation}
The first term is weakly lower semicontinuous by convexity, the second by positivity of $S$, and the third is weakly continuous. It follows that $\J(\mu^*;\mu^*)\le0$. On the other hand, \eqref{eq:limit-yield} ensures $\J(\mu^*;\mu^*)\ge0$ and nonnegativity of all trial payoffs. Thus $\mu^*$ is a diagonal Nash equilibrium; Lemmas~\ref{lem:flow} and \ref{lem:chain} give \eqref{eq:flow-inclusion} and \eqref{eq:balance-from-game}. When $h$ is Lipschitz, the $L^\infty$ ball specified by \eqref{eq:uniform-lip} is convex and closed in $L^1$, hence weakly closed in $L^1(0,\Theta;H)$; the bound therefore passes to $v^*$ and gives \eqref{eq:solution-lip}.

\emph{Uniqueness in the entire temporal-measure class.}
Let $\mu_1,\mu_2\in \Y$ be equilibria with the same $\gamma_0$, and put $z=R\mu_1-R\mu_2$ and $f_j=h-S\widehat{R\mu_j}$. Localized complementarity and cross comparisons using the other rate yield, for every $\vartheta$, 
\begin{equation}\label{eq:unique-cross}
    0\le\int_{[0,\vartheta]}(f_1-f_2,d(\mu_1-\mu_2))_H
    =-\int_{[0,\vartheta]}(S\widehat z,dD_\vartheta z)_H
    =-\frac12(Sz(\vartheta),z(\vartheta))_H.
\end{equation}
Uniform positivity forces $z(\vartheta)=0$ at every time, so $\mu_1=\mu_2$. In particular all subsequential viscous limits coincide.
\end{proof}

The same full-path construction admits approximation with finitely many time
intervals. Restricting only the temporal rate densities provides a Galerkin
scheme that preserves the diagonal-defect formulation.

\begin{proposition}[Full-path temporal Galerkin approximation]\label{prop:temporal}
Under the assumptions of Theorem~\ref{thm:existence}, let $\Y_m$ consist of
measures $v\,d\vartheta$ with $v$ piecewise constant on the dyadic partition
of $[0,\Theta]$ into $2^m$ intervals. For each $\varepsilon>0$, minimize the
\emph{full-path} defect $\I_\varepsilon(v)$ over the densities $v$ with $v\,d\vartheta\in\Y_m$ and
denote the minimizing rate by $v_{m,\varepsilon}$. Then
\begin{equation}\label{eq:Galerkin-strong}
    v_{m,\varepsilon}\to v_\varepsilon
         \quad\text{strongly in }L^2(0,\Theta;H)
         \quad\text{as }m\to\infty.
\end{equation}
There are $m_n\uparrow\infty$ and $\varepsilon_n\downarrow0$ such that
$\mu_n=v_{m_n,\varepsilon_n}d\vartheta$ satisfy
\begin{equation}\label{eq:Galerkin-defects}
    \begin{aligned}
        & \mu_n\stackrel{*}{\rightharpoonup}\mu^*, \quad
        \sup_n|\mu_n|_H([0,\Theta])<\infty,
        \\ & \J(\mu_n;\mu_n) \to0,\quad
        \Q(\mu_n)\to0,\quad
        \I_M(\mu_n)\to0\quad\text{for every fixed }M>0.
    \end{aligned}
\end{equation}
The rates can also be chosen to converge weakly in $L^1(0,\Theta;H)$ to $v^*$.
\end{proposition}
\begin{proof}
Let $P_m$ be temporal interval averaging. It is a contraction in $L^2$
and $P_mv_\varepsilon\to v_\varepsilon$ strongly. Convexity and continuity
of the expression \eqref{eq:viscous-defect-expression} under strong $L^2$
convergence imply $\I_\varepsilon(P_mv_\varepsilon)\to0$. The restricted
minimizer has no larger defect; $\varepsilon$-strong convexity gives
\begin{equation}\label{eq:Galerkin-strong-bound}
    \frac\varepsilon2
       \|v_{m,\varepsilon}-v_\varepsilon\|_{L^2}^2
    \le \I_\varepsilon(v_{m,\varepsilon})\to0.
\end{equation}
At fixed $\varepsilon$, the diagonal payoff, the $L^1$ rate norm, and
$\Q$ are continuous under this convergence. Choose $m_n$ sufficiently large
that all three differences from $v_{\varepsilon_n}$ tend to zero.
Lemmas~\ref{lem:estimate} and \ref{lem:bounded-defect} yield
\eqref{eq:Galerkin-defects}. The uniform integrability and uniqueness
arguments in Theorem~\ref{thm:existence} identify the limit.
No incremental minimization is involved: every $v_{m,\varepsilon}$ minimizes
a functional of the complete rate path.
\end{proof}

\begin{remark}[Scope of the measure statement]\label{rem:H-measures}
{\rm The measure space $\M([0,\Theta];H)$ permits \emph{temporal} atoms and singular rates while maintaining an $L^2$ spatial slip state. Theorem~\ref{thm:existence} proves temporal absolute continuity as a consequence of the forcing assumptions and positive hardening, rather than building it into the game. On the completed graph of BV loading the forcing is Lipschitz, so the equilibrium is graph-Lipschitz by \eqref{eq:solution-lip}. Its physical-time representative is BV and can have loading-induced jumps.}\hfill$\square$
\end{remark}

\begin{remark}[Game-theoretic rate-independent limit]\label{rem:vanishing-hardening-game}
{\rm The rate-independent limit $\mu_0\to 0$ constitutes a natural limit for elucidation. However, the essential obstruction is the loss of coercivity, see also \cite{BartelsMielkeRoubicek2012}. Thus, a complete evolutionary game-theoretic limit in the sense of \cite{ortiz2026microstructure} would have to establish an appropriate compactness theory or identify a larger state space such as measure-valued plastic strains, including boundary contributions \cite{DalMasoDeSimoneMora2006, TemamStrang1980}. It would also require a lower-bound inequality and recovery of complete histories preserving causal reconstruction, loading work, and the \emph{full} slip-system dissipation, as well as a precise relationship between limits of positive-hardening Nash equilibria and Nash equilibria of the limiting game.  In the absence of strict hardening, the latter may form a nonunique set, raising a further question of selection by vanishing hardening or by the order of the vanishing-hardening and vanishing-viscosity limits, see the broader discussion of rate-independent solution selection in \cite{MielkeRossiSavare2016}. Addressing these questions constitutes a substantial research program that would distract from the main aim of the present work, which is to understand the connection between latent hardening and cell formation in an evolutionary setting, and therefore will not be pursued here \emph{brevitatis causa}. }\hfill$\square$
\end{remark}

\section{No-crossing slip histories and the pure game}\label{sec:nocross}

We now restrict the realized slip histories by a scalar interaction of their dislocation currents expressing the inability of dislocation lines to cross each other. The restriction acts on complete pure paths, not on the competitor rate at a frozen state. This separation will be important for the subsequent relaxation.

\subsection{Smooth Gau{\ss} interaction and the chosen geometric resolution}

The interaction is modeled on the classical Gau{\ss} linking integral for closed filaments, also used in the study of vortex linkage \cite{Moffatt1969}. Because smooth dislocation currents may intersect, we distinguish the scalar interaction from an unrestricted topological non-intersection condition.

For a smooth slip field $\gamma=(\gamma_1,\ldots,\gamma_N)$, the dislocation current associated with system $i$ is
\begin{equation}\label{eq:currents}
    j_i[\gamma_i]=\frac{\nabla\gamma_i\times m_i}{|b_i|},
    \quad |b_i|>0,
\end{equation}
where $b_i$ is the Burgers vector. For compactly supported smooth slip fields, the pairwise scalar Gau{\ss} interaction is
\begin{equation}\label{eq:Gauss-double}
    L_{ij}(\gamma)=\frac1{4\pi}
       \int_\Omega\int_\Omega
       \frac{x-y}{|x-y|^3}\cdot
        \bigl(j_i[\gamma_i](x)\times j_j[\gamma_j](y)\bigr)
                         \,dy\,dx,\quad i<j.
\end{equation}
The corresponding local formula, for the boundary convention of compact support (or full-space zero extensions when appropriately defined), is
\begin{equation}\label{eq:Gauss-local}
    L_{ij}(\gamma)
       =\frac1{|b_i||b_j|}
          \int_\Omega\gamma_j
                 (m_i\times m_j)\cdot\nabla\gamma_i\,dx.
\end{equation}
To derive this local formula, extend the compactly supported fields by zero and set $A_i=\gamma_i m_i/|b_i|$, so that $j_i=\nabla\times A_i$. The Biot--Savart field of $j_j$ is the solenoidal projection of $A_j$. Since $j_i$ is divergence-free,
\begin{equation}
    L_{ij}(\gamma)
    =\int_{\mathbb R^3}j_i\cdot A_j\,dx
    =\frac1{|b_i||b_j|}\int_\Omega
    \gamma_j m_j\cdot(\nabla\gamma_i\times m_i)\,dx,
\end{equation}
which is \eqref{eq:Gauss-local} by the scalar triple-product identity. For disjoint closed currents this formula agrees with the usual Gau{\ss} linking interaction. At intersections or contacts there need not be a canonical integer linking number. The cell-confined convention below is therefore a specified relaxation of a scalar Gau{\ss}-interaction constraint, not a general assertion that contacting curves have zero topological linking.

\begin{definition}[Sobolev pure trajectories]\label{def:smooth-pure}
A pure slip trajectory is a path satisfying
\begin{equation}\label{eq:smooth-class}
    \gamma\in W^{1,1}(0,\Theta;H)
       \cap C([0,\Theta];H_0^1(\Omega;\R^N)),
\end{equation}
and the pairwise scalar Gau{\ss}-zero conditions
\begin{equation}\label{eq:Gauss-pure}
    L_{ij}(\gamma(\vartheta))=0,
       \quad i<j,\quad 0\le\vartheta\le\Theta.
\end{equation}
\end{definition}

We note that, for fields in $H_0^1(\Omega;\R^N)$, the interaction is given by \eqref{eq:Gauss-local} and is well-defined, since
\begin{equation}\notag
    |L_{ij}(\gamma)|
       \le\frac{|m_i\times m_j|}{|b_i||b_j|}
          \|\gamma_j\|_{L^2(\Omega)}
          \|\nabla\gamma_i\|_{L^2(\Omega)}.
\end{equation}
Finite-rank smooth paths of the form used in Section~\ref{sec:relax} are a subclass of the class of admissible paths set forth by Def.~\ref{def:smooth-pure}. The Gau{\ss}-zero condition requires only vanishing pairwise scalar interaction. It does not require the resolved currents to be disjoint or exclude intersections of dislocation cores. Its realized rate is $\mu=D_\vartheta\gamma=\dot\gamma\,d\vartheta$. The associated causal reconstruction uses the trajectory's actual initial slip $\gamma(0)$. 

In the pure diagonal game the frozen-state payoff is the unchanged unconstrained function
$\J(\nu;\mu)$ of \eqref{eq:payoff}, with $\nu\in\M([0,\Theta];H)$ free of any Gau{\ss} restriction.
For every admissible pure trajectory $\gamma=R\mu$ and fixed $M>0$, the bounded-competitor defect is simply
\begin{equation}\label{eq:pure-defect}
    \I_M(\mu)=\J(\mu;\mu)+M \Q(\mu).
\end{equation}
It is evaluated with the trajectory's actual initial slip $\gamma(0)$ as the prescribed
pre-initial state; thus $D\gamma$ has no initial atom. The Gau{\ss}-zero condition restricts
the admissible realized trajectories through Definition~\ref{def:smooth-pure}, not the
competitor class or the defect functional. Displacement and stress have already been
eliminated by \eqref{eq:u-minimizer}. We use the same base symbol $\I$ for the defect, its sequential envelopes
(marked by an overbar), and its wall-augmented extensions (marked by additional
indices). All defect functionals, payoffs and residuals take rates as arguments. In Sections~\ref{sec:nocross}--6, the actual initial slip is understood as a parameter of each evaluation, and convergence of reconstructed states includes convergence of these initial slips.

Since the Gau{\ss} condition restricts only the realized history, the
bounded-competitor equilibrium criterion from the unconstrained game remains
available. The next proposition makes this inheritance explicit.

\begin{proposition}[Equilibrium is detected by bounded competitors]
\label{prop:pure-zero}
If a smooth pure history satisfies $|D\gamma|_H([0,\Theta])\le A<M$, then
\begin{equation}\label{eq:pure-zero}
    \I_M(D\gamma)\ge(M-A)\Q(D\gamma)\ge0.
\end{equation}
For such a pure history, $\I_M(D\gamma)=0$ holds if and only if $D\gamma$ is a diagonal equilibrium of the unconstrained reduced game.
\end{proposition}
\begin{proof}
The Gau{\ss} condition restricts only the realized path, while the frozen competitor class is unchanged. Apply Lemma~\ref{lem:bounded-defect}.
\end{proof}

\subsection{Instability of the scalar Gau{\ss} interaction in $L^2$}

The Gau{\ss} interaction contains first spatial derivatives and is not continuous under strong $L^2$ convergence. In particular, hardening does not make its zero set closed. The following oscillatory construction shows that this failure persists even when the quadratic hardening energy converges.

\begin{lemma}[Failure of strong $L^2$ closedness]\label{lem:nonclosed}
Suppose $m_i\times m_j\ne0$ for some pair of slip systems $i$ and $j$. Then, there are smooth compactly supported fields $\gamma^n\to\gamma$ strongly in $H$, such that
\begin{equation}\label{eq:nonclosed}
    L_{ij}(\gamma^n)=0\quad\text{for every }n,
    \quad L_{ij}(\gamma)\ne0.
\end{equation}
In addition, the quadratic hardening energies of $\gamma^n$ converge to that of $\gamma$.
\end{lemma}
\begin{proof}
Choose $f_i,f_j\in C_c^\infty(\Omega)$ with a nonzero interaction and let $a=m_i\times m_j$ and $k=a/|a|$. Take a nonzero $\zeta\in C_c^\infty(\Omega)$ and set, with all other components fixed,
\begin{equation}\label{eq:oscillatory-fields}
    \gamma_i^n=f_i+n^{-1/2}\zeta\sin(nk\cdot x),\quad
    \gamma_j^n=f_j+c_n n^{-1/2}\zeta\cos(nk\cdot x).
\end{equation}
Write $L_{ij}(\gamma^n)=A_n+c_nB_n$. By \eqref{eq:Gauss-local} and integration by parts against the fixed smooth field $f_j$,
\begin{subequations}
    \begin{align}
        &
        A_n=L_{ij}(f_i,f_j)+O(n^{-1/2}),
        \\ &
        B_n=\frac{|a|}{|b_i||b_j|}
        \int_\Omega\zeta^2\cos^2(nk\cdot x)\,dx +O(n^{-1/2}).
    \end{align}
\end{subequations}
The leading term in $B_n$ comes from differentiating the rapidly oscillating sine. Since $\cos^2(nk\cdot x)=(1+\cos(2nk\cdot x))/2$, the Riemann--Lebesgue lemma gives $A_n\to L_{ij}(f_i,f_j)\ne0$ and $B_n$ tending to the nonzero coefficient
\begin{equation}\label{eq:oscillatory-slope}
    \frac{|a|}{2|b_i||b_j|}\int_\Omega\zeta^2\,dx\ne0.
\end{equation}
For all sufficiently large $n$, set $c_n=-A_n/B_n$. Then $c_n$ is bounded and $L_{ij}(\gamma^n)=0$ exactly. Both oscillatory corrections tend to zero in $L^2$, so the quadratic hardening energies converge. Relabeling the sequence proves the assertion.
\end{proof}

The cell-confined resolutions in Section~\ref{sec:relax} specify a controlled
geometric class instead of taking an unqualified closure of every possible
singular current configuration. In particular, the relaxation theorem below
concerns the explicit scalar Gau{\ss} condition, not genuine non-intersection of
all dislocation cores.

\section{Full-trajectory relaxation at fixed positive hardening}\label{sec:relax}

The aim of this section is to ascertain whether the no-crossing constraint introduced in Section~\ref{sec:nocross} entails an additional cost at the level of relaxed evolutions. Specifically, for fixed positive hardening modulus $\mu_0>0$, we seek to characterize the sequential relaxation of the pure diagonal defect and its Nash zero set. In contrast to conventional variational relaxation \cite{dalmaso:1993}, the object of relaxation here is not a stored-energy functional but a game-theoretical defect defined over entire trajectories \cite{ortiz2026microstructure}. Our strategy is to construct spatially piecewise-constant slip histories on successively finer tetrahedral meshes. A suitable cell-confined resolution of the dislocation currents ensures the exact vanishing of all pairwise Gau{\ss} interactions at every stage of the evolution. We then establish a lower bound and construct recovery sequences that preserve the complete slip history, initial data, reduced energy, loading work and full crystallographic dissipation. The resulting relaxation is exact: the Gau{\ss} constraint entails no additional cost in the relaxed game, and the unconstrained Nash equilibrium is recoverable by pure cell-structured almost-equilibria. The analysis encompasses both smooth continuum generators and tetrahedral slip generators and proceeds without recourse to incremental minimization.

\subsection{Tetrahedral generators and exact cell-confined Gau{\ss} zero}
\label{subsec:tetra}

The key to the relaxation of the Gau{\ss} constraint is the observation that a cellular arrangement of slip can accommodate arbitrary macroscopic slip histories while maintaining exactly zero pairwise Gau{\ss} interaction. To make this observation precise, we introduce a class of tetrahedral generators consisting of spatially piecewise-constant, temporally evolving slip fields. Such generators approximate arbitrary $W^{1,1}(0,\Theta;H)$ slip histories strongly without increasing their temporal variation. By resolving the cell boundaries using a common smooth cutoff for all slip systems within each cell, we obtain admissible smooth histories for which the pairwise Gau{\ss} interactions vanish identically, even at finite cell size. This construction provides the geometric basis for the subsequent recovery of entire slip trajectories under the no-crossing constraint.

Let $\{\mathcal T_h\}$ be a shape-regular conforming family of tetrahedral meshes with maximum diameter tending to zero. On curved domains assume the usual boundary fitting and conforming approximation properties. Set
\begin{equation}\label{eq:FE-spaces}
    H_h=\{\gamma\in L^2(\Omega;\mathbb{R}^N) \,:\, 
    \gamma|_K\text{ is constant for every cell }
    K\in\mathcal T_h\} ,
\end{equation}
and let $\Pi_h:H\to H_h$ be the corresponding orthogonal projection, given by cell averaging. A tetrahedral slip generator is, then,
\begin{equation}\label{eq:FE-generator}
    \gamma_h(\vartheta,x)
       =\sum_{K\in\mathcal T_h}a_K(\vartheta)\mathbf1_K(x),
       \quad a_K\in W^{1,1}(0,\Theta;\R^N).
\end{equation}
The generator is not required to satisfy a reduced evolution equation. The game tests its frozen-state defect. At every time its elastic displacement is obtained exactly by elastic energy minimization in $g+V$, see Section~\ref{sec:reduced-energy}.

Choose $\varphi_K^\delta\in C_c^\infty(K)$ with $0\le\varphi_K^\delta\le1$ and $\varphi_K^\delta\to\mathbf1_K$ as $\delta\downarrow0$ strongly in $L^2(\Omega)$. Use the same cutoff for all slip systems in a cell to obtain
\begin{equation}\label{eq:FE-cutoff}
    \gamma_{h,i}^\delta(\vartheta,x)
       =\sum_{K\in\mathcal T_h}a_{K,i}(\vartheta)
                                       \varphi_K^\delta(x).
\end{equation}
For any common-cutoff resolution \eqref{eq:FE-cutoff}, define the cell-confined relaxed pairwise Gau{\ss} interaction as
\begin{equation}
    \LL_{ij}^{h,\mathrm{rel}}(\gamma_h)
    :=
    \lim_{\delta\downarrow 0}
    \sup_{\vartheta\in[0,\Theta]}
    \left|L_{ij}(\gamma_h^\delta(\vartheta))\right|.
\end{equation}
The existence of the limit and its independence of the choice of cutoff functions follow from the next lemma.

\begin{lemma}[Exact cellwise Gau{\ss} identity]\label{lem:Gauss-zero}
For every tetrahedral generator \eqref{eq:FE-generator}, every common-cutoff resolution \eqref{eq:FE-cutoff} and every $i<j$,
\begin{equation}\label{eq:Gauss-zero}
    L_{ij}(\gamma_h^\delta(\vartheta))=0 ,
    \quad\text{for all }\vartheta,\delta, \quad\text{and }
    \LL_{ij}^{h,\mathrm{rel}}(\gamma_h)=0.
\end{equation}
Both hardening energy and full crystallographic dissipation converge under resolution,
\begin{equation}\label{eq:cutoff-hardening}
    \sup_{\vartheta}\bigl|\|\gamma_h^\delta(\vartheta)\|_H^2
    -\|\gamma_h(\vartheta)\|_H^2\bigr|\to0,
    \quad
    \int_0^\Theta\Psi(\dot\gamma_h^\delta)\,d\vartheta
    \to\int_0^\Theta\Psi(\dot\gamma_h)\,d\vartheta.
\end{equation}
\end{lemma}
\begin{proof}
Distinct cells have disjoint cutoff supports. With $a_{ij}=m_i\times m_j$, \eqref{eq:Gauss-local} reduces to
\begin{equation}\label{eq:cellwise-proof}
    \begin{aligned}
        L_{ij}(\gamma_h^\delta)
          &=\frac1{|b_i||b_j|}\sum_K a_{K,i}a_{K,j}
                   a_{ij}\cdot\int_K\varphi_K^\delta
                                          \nabla\varphi_K^\delta\,dx\\
          &=\frac1{2|b_i||b_j|}\sum_K a_{K,i}a_{K,j}
                   a_{ij}\cdot\int_K\nabla(\varphi_K^\delta)^2\,dx
            =0.
    \end{aligned}
\end{equation}
Every integral vanishes by compact support inside $K$. There are finitely many cells at fixed $h$, and the coefficients are continuous and absolutely continuous in time. Hence, strong convergence of the cutoffs gives \eqref{eq:cutoff-convergence}. For every fixed mesh,
\begin{equation}\label{eq:cutoff-convergence}
    \gamma_h^\delta\to\gamma_h
                 \text{ in }C([0,\Theta];H),\quad
    \dot\gamma_h^\delta\to\dot\gamma_h
                 \text{ in }L^1(0,\Theta;H).
\end{equation}
Continuity of the $L^2$ norm and of the $L^1$ spatial dissipation with respect to the $H$ norm proves \eqref{eq:cutoff-hardening}. 
\end{proof}

We note that the tetrahedral partition is used solely to generate cellular slip histories and their associated dislocation structures. No corresponding discretization of the elastic displacement field is required. Indeed, since $\gamma_h(\vartheta)\in H$, the elastic minimization of Section~\ref{sec:reduced-energy} applies directly to the tetrahedral slip fields. Consequently, both the tetrahedral generators and their smooth resolutions are governed by the same reduced operator $S$, the same crystallographic dissipation $\Psi$ and the same full-trajectory diagonal game.

\subsection{Trajectory topology, lower bound and exact recovery}
\label{subsec:lower-recovery}

The relaxation topology must control the entire slip trajectory and its temporal measure derivative while retaining a fixed bound on competitor variation. We set up these classes before proving the lower bound and the matching constructions.

Fix $B\ge0$ and competitor and generator budgets $B<A<M$. The target class is
\begin{equation}\label{eq:target-class}
    \X_B=\{\gamma\in W^{1,1}(0,\Theta;H):
        |D\gamma|_H([0,\Theta])\le B\}.
\end{equation}
For the relaxation statement the target initial slip is $\gamma_0$, while each pure generator is evaluated using its own initial slip $\gamma_n(0)$, which must converge to $\gamma_0$. Thus initial values may vary along a recovery sequence. A fixed initial value can only be required when it is representable in the chosen pure class and satisfies the desired pure geometric constraint. Exactly zero initial slip is always representable.

For rates $\mu_n=D\gamma_n$, the full-path topology used here is
\begin{equation}\label{eq:trajectory-topology}
    \gamma_n\to\gamma ,\;\,\text{in }C([0,\Theta];H);
    \quad \mu_n\stackrel{*}{\rightharpoonup}D\gamma ,
                 \;\,\text{in }\M([0,\Theta];H).
\end{equation}
On bounded $H$-variation classes the second convergence follows from the first by distributional differentiation, after subselection, and identifies the unique limit measure. A strict recovery must additionally satisfy the convergence requirement
\begin{equation}\label{eq:strict-slip}
    {\D}(\mu_n;[0,\Theta])\to
                  {\D}(D\gamma;[0,\Theta]).
\end{equation}
For tetrahedral paths the same topology is used, since $H_h$ is a subspace of $H$. Both generating classes use the continuum defect with unrestricted frozen-state competitors.

For $\gamma\in\X_B$ and $\mu=D\gamma$, define the smooth and tetrahedral sequential envelopes in rate coordinates (with the initial-state convergence specified above) as
\begin{equation}\label{eq:envelopes}
    \begin{split}
        &
        \overline{\I}_M^{\mathrm{sm}}(\mu)
          =\inf\Bigl\{\liminf_{n\to\infty}\I_M(D\gamma_n) \,:\,
        \\ & \quad\quad\quad
                \gamma_n\text{ smooth Gau{\ss}-zero},
                \;\, |D\gamma_n|_H\le A,\;\, \gamma_n\to\gamma\text{ as in }
                                  \eqref{eq:trajectory-topology}\Bigr\},
    \end{split}
\end{equation}
and
\begin{equation}
    \begin{aligned}
        &
        \overline{\I}_M^{\mathrm{tet}}(\mu)
          =\inf\Bigl\{\liminf_{n\to\infty}\I_M(D\gamma_{h_n}) \,:\,
        \\ & \quad\quad\quad
                h_n\downarrow0,\ \gamma_{h_n}\in H_{h_n}
                   \text{ as in }\eqref{eq:FE-generator},
          \;\, |D\gamma_{h_n}|_H\le A,
          \;\, \gamma_{h_n}\to\gamma\text{ as in }
                                  \eqref{eq:trajectory-topology}\Bigr\} ,
    \end{aligned}
\end{equation}
respectively. The infimum over an empty class is $+\infty$. Both envelopes use a fixed competitor budget $M$, they are not envelopes of the unrestricted defect.

The following liminf inequality is the first half of the relaxation argument. It uses the centered energy identity, continuity of the hardening energy under strong $L^2$ convergence, and lower semicontinuity of convex one-homogeneous BV functionals \cite{AmbrosioFuscoPallara2000,dalmaso:1993}.

\begin{proposition}[Full-trajectory lower bound]\label{prop:lower}
For every target $\gamma\in\X_B$ and either kind of admissible convergent pure sequence,
\begin{equation}\label{eq:liminf}
    \I_M(D\gamma)\le\liminf_{n\to\infty}\I_M(D\gamma_n),
\end{equation}
Both types of histories are evaluated with the same continuum operator $S$.
\end{proposition}
\begin{proof}
The centered chain rule \eqref{eq:diag-energy} expresses the diagonal payoff as endpoint reduced energies, work of $\dot h$ along the complete path, and total crystallographic dissipation. Under strong $C([0,\Theta];H)$ convergence, the energy and work terms converge; under bounded $H$-variation the convex one-homogeneous dissipation is weak-star lower semicontinuous. For the residual, distance to $K$ is $1$-Lipschitz, so for both generating classes
\begin{equation}\label{eq:Q-continuity}
    |\Q(D\gamma_n)-\Q(D\gamma)|
       \le\|S\|_{\mathcal L(H)}
                    \|\gamma_n-\gamma\|_{C([0,\Theta];H)}.
\end{equation}
Sum the diagonal lower bound and $M$ times the residual to obtain \eqref{eq:liminf}.
\end{proof}

For the matching upper bound we first approximate the entire prescribed trajectory, including its rate. Spatial cell averaging and temporal conditional expectations are contractive, so they preserve the variation budget while giving strong convergence.

\begin{lemma}[Full-path cell averaging and time polygons]
\label{lem:approximation}
Let $\gamma\in W^{1,1}(0,\Theta;H)$. There are tetrahedral paths $\gamma_{h,m}$, piecewise constant in space and affine on a finite temporal partition, such that
\begin{equation}\label{eq:strong-recovery}
    \gamma_{h,m}\to\gamma\;\,\text{in }C([0,\Theta];H),
    \quad\text{and}\quad
    \dot\gamma_{h,m}\to\dot\gamma\;\,\text{in }L^1(0,\Theta;H),
\end{equation}
when $m\to\infty$ and $h\to0$ along a suitable diagonal. They additionally satisfy
\begin{equation}\label{eq:variation-contraction}
    |D\gamma_{h,m}|_H([0,\Theta])
                   \le|D\gamma|_H([0,\Theta])
\end{equation}
and
\begin{equation}\label{eq:strict-recovery}
    \int_0^\Theta\Psi(\dot\gamma_{h,m})\,d\vartheta
         \to\int_0^\Theta\Psi(\dot\gamma)\,d\vartheta.
\end{equation}
If $\gamma(0)=0$, the approximants can satisfy $\gamma_{h,m}(0)=0$ exactly.
\end{lemma}
\begin{proof}
Let $P_m$ be temporal interval averaging on the derivative $v=\dot\gamma$ and set
\begin{equation}\label{eq:time-polygon}
    \gamma_m(\vartheta)
       =\gamma(0)+\int_0^\vartheta(P_m v)(r)\,dr,
    \quad \gamma_{h,m}=\Pi_h\gamma_m.
\end{equation}
The conditional expectations satisfy $P_mv\to v$ in $L^1(0,\Theta;H)$ and $\|P_mv\|_{L^1}\le\|v\|_{L^1}$. The spatial projections satisfy $\Pi_h\to I$ strongly in $H$, are contractions, and converge uniformly on the compact range of $\gamma_m$. Applied to the rate, they converge strongly in $L^1(0,\Theta;H)$. Select a diagonal $(h,m)$ to obtain \eqref{eq:strong-recovery}. The two contractions imply \eqref{eq:variation-contraction}. Since $\Psi$ is Lipschitz on $H$, strong $L^1(0,\Theta;H)$ convergence of the rates gives \eqref{eq:strict-recovery}. Zero initial slip is preserved by both projections.
\end{proof}

The cell averages from the preceding lemma are already admissible for the tetrahedral construction. Resolving them with the common cutoffs of Lemma~\ref{lem:Gauss-zero} also produces smooth pure paths, with the same full-history dissipation and defect in the limit.

\begin{proposition}[Simultaneous smooth and tetrahedral Gau{\ss}-zero recovery]
\label{prop:recovery}
Let $\gamma\in\X_B$ and $B<A<M$. There are sequences of spatially piecewise-constant tetrahedral paths $\gamma_{h_n}$ and smooth continuum Gau{\ss}-zero paths $\gamma_n$, with $h_n\downarrow0$, such that
\begin{subequations}\label{eq:recovery-convergences}
    \begin{align}
        &
        \gamma_{h_n},\gamma_n\to\gamma, 
                              &\text{in }C([0,\Theta];H),
        \\ &
        \dot\gamma_{h_n},\dot{\gamma}_n\to\dot\gamma ,
                              &\text{in }L^1(0,\Theta;H),
        \\ &
        |D\gamma_{h_n}|_H\le A, \quad |D\gamma_n|_H \le A,
        \\ &
        \LL^{h_n,\mathrm{rel}}_{ij}(\gamma_{h_n})=0, \quad
                L_{ij}(\gamma_n(\vartheta))=0 ,
                              &\text{for all }i<j,\ \vartheta.
    \end{align}
\end{subequations}
The full slip dissipation and the hardening energy converge, and
\begin{equation}\label{eq:defect-recovery}
    \I_M(D\gamma_{h_n})\to \I_M(D\gamma),\quad
    \I_M(D\gamma_n)\to \I_M(D\gamma).
\end{equation}
When $\gamma(0)=0$, both sequences can preserve exactly zero initial slip.
\end{proposition}
\begin{proof}
Choose $\gamma_{h_n}$ from Lemma~\ref{lem:approximation}. Lemma~\ref{lem:Gauss-zero} gives exact cell-confined Gau{\ss} zero for each piecewise-constant path. The exact continuum elastic minimization, the strong convergence of the slip path and rate, and the Lipschitz property of $\Psi$ give convergence of the diagonal payoffs, residuals, hardening energy, and full dissipation. Hence, the first convergence in \eqref{eq:defect-recovery}.

For each $h_n$ choose a common-cutoff smooth resolution $\gamma_n=\gamma_{h_n}^{\delta_n}$ with $\delta_n\downarrow0$ sufficiently rapidly that the errors in \eqref{eq:cutoff-convergence} are smaller than $1/n$. The cellwise Gau{\ss} interactions vanish identically, without any oscillatory correction. Because the cutoffs have disjoint supports and lie between zero and one, multiplication by them is a contraction on the $H$ norm of the coefficients and their time rates. Thus,
\begin{equation}\label{eq:cutoff-budget}
    |D\gamma_n|_H([0,\Theta])
        \le|D\gamma_{h_n}|_H([0,\Theta])\le B<A.
\end{equation}
The smooth rates and paths converge strongly to the target. Using the exact continuum elastic minimizer, \eqref{eq:Q-continuity} and the Volterra diagonal identity then give the second convergence in \eqref{eq:defect-recovery}. At zero initial slip the cutoffs remain zero at the initial time.
\end{proof}

\subsection{Exact relaxation and the Nash zero set}

The full-trajectory lower bound and simultaneous recovery sequences now identify the two sequential envelopes. In particular, the cell-confined scalar Gau{\ss} condition adds no relaxed cost on the bounded path class, and the zero set can be identified using the original Nash game.

\begin{theorem}[Exact cell-confined Gau{\ss} relaxation with hardening]
\label{thm:relax}
Fix $\mu_0>0$, $\tau_0>0$, a loading graph with
$h\in W^{1,1}(0,\Theta;H)$, and budgets $B<A<M$. For every
$\gamma\in\X_B$ with $\mu=D\gamma$, the two sequential envelopes satisfy
\begin{equation}\label{eq:main-relaxation}
    {
        \overline{\I}_M^{\mathrm{sm}}(\mu)
           =\overline{\I}_M^{\mathrm{tet}}(\mu)
           = \I_M(\mu)
           =\J(\mu;\mu)+M \Q(\mu).
    }
\end{equation}
One entire Gau{\ss}-zero recovery sequence attains the upper bound in each
generating class. In particular,
\begin{equation}\label{eq:relaxed-zero}
    \{\gamma\in\X_B:
             \overline{\I}_M^{\mathrm{sm}}(D\gamma)=0\}
     =\{\gamma\in\X_B:\I(D\gamma)=0\},
\end{equation}
and the same equality holds for the tetrahedral envelope.
\end{theorem}
\begin{proof}
Proposition~\ref{prop:lower} gives the lower bound for both envelopes.
Proposition~\ref{prop:recovery} supplies matching upper bounds with a single
full-history recovery diagonal. Since $|D\gamma|_H\le B<M$,
Lemma~\ref{lem:bounded-defect} identifies zeros of $\I_M$ with unrestricted
diagonal equilibria. This proves \eqref{eq:main-relaxation}--
\eqref{eq:relaxed-zero}.
\end{proof}

The unique unconstrained equilibrium is an important target of the envelope
identity. Its projection estimate provides the needed variation bound, hence
the same construction recovers this equilibrium with Gau{\ss}-zero pure
histories.

\begin{corollary}[Recovery of the unique hardening equilibrium]
\label{cor:eq-recovery}
Assume the completed-graph loading and initial hypotheses of
Theorem~\ref{thm:existence}, with $h$ Lipschitz. Let $\gamma^*$ be its unique
unconstrained Nash path and $\mu^*=D\gamma^*$ its rate. If
\begin{equation}\label{eq:B-choice}
    B\ge\frac1{\mu_0}\int_0^\Theta\|\dot h(r)\|_H\,dr
\end{equation}
and $B<A<M$, then
\begin{equation}\label{eq:zero-recovery}
    \overline{\I}_M^{\mathrm{sm}}(\mu^*)
       =\overline{\I}_M^{\mathrm{tet}}(\mu^*)=0.
\end{equation}
Both types of Gau{\ss}-zero pure almost-equilibrium recovery preserve the
entire slip history, the hardening energy and full crystallographic
dissipation. For $\gamma_0=0$ they may preserve the initial slip exactly.
\end{corollary}
\begin{proof}
Theorem~\ref{thm:existence} and \eqref{eq:uniform-rate} place
$\gamma^*$ in $\X_B$. Its Nash defect vanishes. Apply
Theorem~\ref{thm:relax} and Proposition~\ref{prop:recovery}.
\end{proof}

\begin{remark}[Fixed initial conditions and the geometric convention] \label{rem:initial}
{\rm The envelopes allow converging initial values. A fixed nonzero $\gamma_0\in H$ need not be a smooth Gau{\ss}-zero field or a piecewise-constant field on every mesh; exact fixed-initial pure approximation may therefore be empty. Exactly zero initial data are preserved at every level. The zero interaction in Lemma~\ref{lem:Gauss-zero} is a consequence of the cell-confined closure of each current. It does not assert that arbitrary cross-cell or globally transmitted dislocation currents have zero linking.} \hfill$\square$
\end{remark}

\section{Dislocation line tension and a compatible geometrical wall game}
\label{sec:wall-game}

We now introduce dislocation line tension into the full-trajectory game, following the physical considerations of Section~\ref{sec:intro}. In the theory of continuously distributed dislocations \cite{Mura1987}, the Nye dislocation density tensor \cite{Nye1953} is given by $\alpha=\operatorname{curl}\beta^p$, where $\beta^p=\sum_{i=1}^N\gamma_i s_i\otimes m_i$ is the plastic distortion and the curl is taken row-wise. For a common Burgers vector magnitude $b$ and dislocation line energy per unit length $T_0$, Conti and Ortiz \cite[Eq.~(2.4)]{ContiOrtiz2005} consider the self-energy $(T_0/b) |\operatorname{curl}\beta^p|(\Omega)$, where the total variation is understood in the sense of measures. In keeping with the slip-system-resolved description of the present work, we evaluate the dislocation content separately on each slip system, rather than allowing cancellation between different systems in the resultant tensor $\alpha$. A related distinction arises in the constrained two-slip problem of \cite[Eq.~(4.2) and the ensuing discussion]{ContiOrtiz2005}, where the relaxed line energy can be nonzero even when the resultant distributional curl vanishes. For the present model the corresponding energy charges the total variation of each $D_x\gamma_i\times m_i$; on a piecewise-constant slip field it charges the net slip jumps on the walls, with the appropriate crystallographic orientation factors. 

The formulation is chosen so that setting the line-tension coefficient to zero gives \emph{exactly} the pure game of Section~\ref{sec:nocross} and, for tetrahedral generators, exactly the tetrahedral pure game of Section~\ref{subsec:tetra}. In particular, neither the realized Gau{\ss} convention nor the frozen-state competitor space is changed at zero tension. This compatibility requirement motivates the resolved continuum wall force and the discrete subgradient construction below, and distinguishes the game from a sharp-interface shape game with additional singular wall-velocity competitors. The latter requires a separate limiting analysis. Our objective is to identify the full-trajectory sequential envelope as tension vanishes, under conditions controlling the wall force at the chosen resolution, rather than to determine finite-tension microstructural scales.

\subsection{Compatible wall measures and the sharp line-tension energy}
\label{subsec:wall-states}

Let $H=L^2(\Omega;\R^N)$ as in Section~\ref{sec:kinematics}. As in the preceding sections, we use ordinary Roman letters for functionals of instantaneous states and calligraphic letters for functionals of complete histories. For $\gamma\in H$, define the extended-valued, anisotropic variation
\begin{equation}\label{eq:wall-area}
    A(\gamma)
        =\sum_{i=1}^N|m_i\times D_x\gamma_i|(\Omega),
\end{equation}
with value $+\infty$ if any of the indicated distributional derivatives fails to be a finite vector-valued Radon measure. In particular, for $\gamma\in H_0^1(\Omega;\R^N)$,
\begin{equation}\label{eq:wall-smooth-area}
    A(\gamma)
        =\sum_{i=1}^N\int_\Omega
                     |m_i\times\nabla\gamma_i|\,dx.
\end{equation}
The functional $A:H\to[0,+\infty]$ is proper, convex, and lower semicontinuous in $H$. Indeed, its distributional dual representation as a supremum against smooth compactly supported vector tests makes it a supremum of continuous linear functionals.

For $\gamma\in BV(\Omega;\R^N)\cap H$ (in particular, for the Sobolev pure histories and the piecewise-constant states below), the compatible geometric wall measures are
\begin{equation}\label{eq:wall-measures}
    \Lambda_i=D_x\gamma_i,
    \quad
    \rho_i=\frac{\Lambda_i\times m_i}{|b_i|},
    \quad i=1,\ldots,N.
\end{equation}
The complete compatible state can be represented by
\begin{equation}\label{eq:wall-state}
    z=\bigl(\bar\gamma,\Lambda_1,\ldots,\Lambda_N\bigr),
    \quad
    \bar\gamma=\frac1{|\Omega|}\int_\Omega\gamma\,dx.
\end{equation}
On a connected domain, compatible gradients together with the mean reconstruct the full slip field $\gamma_z$. Thus the wall measures are not freely independent of the slips: compatibility retains the slip components and hardening history that the dislocation currents alone would not determine.

For a finite partition $\mathcal P$ of $\Omega$ into cells $K$ of finite perimeter, with cell-wise constant slip amplitudes $a_K\in\R^N$, write
\begin{equation}\label{eq:wall-slip}
    \gamma_{\mathcal P,a}
        =\sum_{K\in\mathcal P}a_K\mathbf1_K.
\end{equation}
At each fixed time this representation specializes to the tetrahedral slip generators \eqref{eq:FE-generator} of Section~\ref{subsec:tetra} when $\mathcal P=\mathcal T_h$. For distinct cells $K,L\in\mathcal P$, let $\Sigma_{KL}=\partial^*K\cap\partial^*L\cap\Omega$ denote their common interface, where $\partial^*$ denotes the reduced boundary. Let $\nu_{KL}$ be the unit normal directed from $K$ to $L$ and set $[a_i]_{KL}=a_{L,i}-a_{K,i}$. Choosing an arbitrary ordering of the cells so that each interface is counted once, we have
\begin{equation}\label{eq:wall-gradient}
    \Lambda_i
        =\sum_{K<L}[a_i]_{KL}\nu_{KL}\,
            \mathcal H^2\!\llcorner\Sigma_{KL}.
\end{equation}
The expression is independent of the ordering, since reversing the orientation changes the signs of both $[a_i]_{KL}$ and $\nu_{KL}$.

We denote the physical line tension (energy per unit dislocation length) by $T_0\ge0$ and its Burgers-vector-normalized value by $\lambda=T_0/b$ for a common Burgers vector magnitude $b>0$. More generally, retaining a common normalized coefficient $\lambda$ when the magnitudes $|b_i|$ differ corresponds to physical line tensions $T_i=\lambda|b_i|$ on the individual slip systems. The physical interfacial self-energy is 
\begin{equation}\label{eq:wall-tension}
        G_{\lambda}(\gamma_{\mathcal P,a})
            =\lambda A(\gamma_{\mathcal P,a})
            =\lambda\sum_{K<L}
                \int_{\Sigma_{KL}}
                   \sum_{i=1}^N|[a_i]_{KL}|
                   |m_i\times\nu_{KL}|
                \,d\mathcal H^2
            =\sum_{i=1}^N T_i\,|\rho_i|(\Omega),
\end{equation}
where $\lambda\ge0$ is the Burgers-vector-normalized line tension introduced above. In particular, for $|b_i|=b$ on all slip systems, $G_{\lambda}(\gamma_{\mathcal P,a})=T_0\sum_{i=1}^N|\rho_i|(\Omega)$, as required for a constant physical line tension $T_0$. This energy charges the \emph{net slip jump} on a wall, not both faces of an artificial cell-confined cutoff. The scalar Gau{\ss} constraint, however, retains precisely the specified current-resolution convention of Sections~\ref{sec:nocross}--\ref{sec:relax}. No identification of that convention with arbitrary sharp-interface linking is asserted.

\subsection{The resolved geometrical game and its zero-tension trace}
\label{subsec:wall-resolved-game}

The admissible continuum pure histories at every $\lambda\ge0$ are exactly the Sobolev Gau{\ss}-zero histories of Definition~\ref{def:smooth-pure}. A pure history determines a time-dependent compatible state $z(\vartheta)$ through \eqref{eq:wall-measures}-- \eqref{eq:wall-state}. Its geometry can evolve in time; no fixed spatial basis or stationary wall partition is prescribed. The frozen-state competitors remain the full space $\Y=\M([0,\Theta];H)$ of Section~\ref{sec:game}, with the same $H$-variation budget $M$. In particular, a competitor is not restricted to tangent directions of a chosen partition and need not satisfy the Gau{\ss} constraint.

To obtain an $H$-valued wall force while retaining this competitor space, we fix a spatial resolution $\epsilon>0$ and take the Moreau--Yosida regularization of \eqref{eq:wall-area}
\begin{subequations}\label{eq:wall-moreau}
    \begin{align}
        &
        A_\epsilon(\gamma)
            =\inf_{\eta\in H}\left\{
                 A(\eta)
                   +\frac1{2\epsilon}\|\eta-\gamma\|_H^2
                                        \right\},
        \\ &
        R_\epsilon\gamma
            =\operatorname*{argmin}_{\eta\in H}\left\{
                 A(\eta)
                   +\frac1{2\epsilon}\|\eta-\gamma\|_H^2
                                        \right\},
        \\ &
        q_\epsilon(\gamma)
            =D_HA_\epsilon(\gamma)
              =\frac{\gamma-R_\epsilon\gamma}{\epsilon}.
    \end{align}
\end{subequations}
The minimizer exists uniquely. The function $A_\epsilon$ is convex and continuously differentiable on $H$, and $q_\epsilon$ is $1/\epsilon$-Lipschitz and $q_\epsilon(0)=0$. Hence,
\begin{equation}\label{eq:wall-force-bound}
    \|q_\epsilon(\gamma)\|_H
       \le\frac{\|\gamma\|_H}{\epsilon}.
\end{equation}
For every fixed $\gamma\in H$, $A_\epsilon(\gamma) \uparrow A(\gamma)$ as $\epsilon\downarrow0$, with the value $+\infty$ allowed. Thus \eqref{eq:wall-moreau} regularizes the driving force, without changing the sharp-wall energy targeted at fixed geometry.

For a realized rate $\mu=D\gamma$, with $\gamma$ reconstructed from its prescribed initial slip, the reduced potential and frozen-state payoff are
\begin{equation}\label{eq:wall-reduced-energy}
    E_{\lambda,\epsilon}(\gamma,\vartheta)
       =E(\gamma,\vartheta)
             +\lambda A_\epsilon(\gamma),
\end{equation}
and
\begin{equation}\label{eq:wall-payoff}
    \J_{\lambda,\epsilon}(\nu;\mu)
       =\mathcal D(\nu;[0,\Theta])
          +\int_{[0,\Theta]}
            \bigl(S\gamma(\vartheta)-h(\vartheta)
                  +\lambda q_\epsilon(\gamma(\vartheta)),
                  d\nu(\vartheta)\bigr)_H ,
\end{equation}
respectively. Here, $\gamma$ is the \emph{realized}, absolutely continuous pure path reconstructed from $\mu=D\gamma$, initialized at its actual value $\gamma(0)$, and the second integral is the polar pairing with the continuous $H$-valued frozen force. The pure bounded-competitor defect is
\begin{equation}\label{eq:wall-defect}
    \I_{M,\lambda,\epsilon}^{\mathrm{nc}}(\mu)
      =\sup_{|\nu|_H([0,\Theta])\le M}
          \bigl\{\J_{\lambda,\epsilon}
                          (\mu;\mu)
                  -\J_{\lambda,\epsilon}(\nu;\mu)
          \bigr\},
\end{equation}
with value $+\infty$ outside the pure class. The realized rate is constrained only through the realized Gau{\ss}-zero path; the trial rate is unrestricted, exactly as in Section~\ref{sec:nocross}.

We first establish the compatibility of the geometrical wall game with the pure game of Section~\ref{sec:nocross} in the absence of line tension. In addition, we derive a quantitative estimate of the effect of line tension on the diagonal defect, which will provide the basis for the subsequent analysis of the joint limit of vanishing line tension and spatial resolution.

\begin{proposition}[Exact zero-tension trace and uniform defect estimate]
\label{prop:wall-pointwise}
For every $\epsilon>0$, every pure Sobolev Gau{\ss}-zero history $\gamma$, and every $M>0$,
\begin{equation}\label{eq:wall-pointwise}
        \J_{0,\epsilon}(\nu;D\gamma)
           =\J(\nu;D\gamma), \quad
                     \text{for every }\nu\in \Y,\quad
        \I_{M,0,\epsilon}^{\mathrm{nc}}(D\gamma)
           =\I_M(D\gamma).
\end{equation}
Moreover, for $\lambda\ge0$,
\begin{equation}\label{eq:wall-defect-formula}
    \begin{aligned}
        \I_{M,\lambda,\epsilon}^{\mathrm{nc}}(D\gamma)
           =\J_{\lambda,\epsilon}
                          (D\gamma;D\gamma)
           +M\max_{0\le\vartheta\le\Theta}
               \operatorname{dist}_H\bigl(
                     h(\vartheta)-S\gamma(\vartheta)
                         -\lambda q_\epsilon(\gamma(\vartheta)),K
                                      \bigr),
    \end{aligned}
\end{equation}
and
\begin{equation}\label{eq:wall-defect-estimate}
    \left|\I_{M,\lambda,\epsilon}^{\mathrm{nc}}(D\gamma)
                    -\I_M(D\gamma)\right|
       \le\frac{\lambda}{\epsilon}
          \|\gamma\|_{C([0,\Theta];H)}
          \Big(M+\int_0^\Theta\|\dot\gamma\|_H\,d\vartheta\Big).
\end{equation}
The diagonal payoff satisfies the complete-path energy identity
\begin{equation}\label{eq:wall-chain-rule}
        \J_{\lambda,\epsilon}
                  (D\gamma;D\gamma)
           =E_{\lambda,\epsilon}
                          (\gamma(\Theta),\Theta)
                -E_{\lambda,\epsilon}
                          (\gamma(0),0)
             +\int_0^\Theta\Psi(\dot\gamma)\,d\vartheta
                +\int_0^\Theta
                      (\dot h,\gamma)_H\,d\vartheta.
\end{equation}
\end{proposition}
\begin{proof}
At $\lambda=0$, the wall-force term vanishes identically, $E_{0,\epsilon}=E$, and the pure class, initial convention, and competitor space are exactly those of Definition~\ref{def:smooth-pure} and \eqref{eq:pure-defect}. Support-function duality as in Lemma~\ref{lem:bounded-defect} gives \eqref{eq:wall-defect-formula}; the maximizing frozen force is continuous in time. The Lipschitz property of distance to $K$, \eqref{eq:wall-force-bound}, and the elementary diagonal estimate
\begin{equation}\notag
    \left|\int_0^\Theta
          (\lambda q_\epsilon(\gamma),\dot\gamma)_H
                      \,d\vartheta\right|
      \le\lambda\|q_\epsilon(\gamma)\|_{C([0,\Theta];H)}
                    \int_0^\Theta\|\dot\gamma\|_H\,d\vartheta
\end{equation}
prove \eqref{eq:wall-defect-estimate}. Finally, the ordinary chain rule for the continuously differentiable convex function $A_\epsilon$ along $\gamma\in W^{1,1}(0,\Theta;H)$, combined with Lemma~\ref{lem:chain}, yields \eqref{eq:wall-chain-rule}.
\end{proof}

Equation~\eqref{eq:wall-pointwise} is an identity of \emph{games}, not only of stored energies: it includes all frozen competitors and the actual initial state. Monotonicity in $\lambda$ of the stored potential does not imply monotonicity of the diagonal defect, which contains the signed wall-force pairing. The estimate \eqref{eq:wall-defect-estimate} supplies the needed control instead.

\subsection{Tetrahedral wall generators and exact discrete compatibility}
\label{subsec:wall-discrete}

We now specialize the cellular construction of Section~\ref{subsec:wall-states} to the tetrahedral partition $\mathcal P=\mathcal T_h$ of Section~\ref{subsec:tetra}. Let $H_h$ be the corresponding slip space \eqref{eq:FE-spaces} and write, at each fixed time, $\gamma_h=\sum_{K\in\mathcal T_h}a_K\mathbf1_K$ as in \eqref{eq:FE-generator}. We retain the exact continuum reduced energy and operator $S$.

Let $\mathcal F_h^{\mathrm{int}}$ denote the set of interior faces of $\mathcal T_h$. For a face $F=\Sigma_{KL}$ (up to a set of zero $\mathcal H^2$ measure), choose $\nu_F=\nu_{KL}$ and define the oriented jump $[\gamma_{h,i}]_F=[a_i]_{KL}=a_{L,i}-a_{K,i}$. Specializing \eqref{eq:wall-gradient}--\eqref{eq:wall-tension} gives the exact net-jump wall variation
\begin{equation}\label{eq:wall-discrete-area}
    A_h(\gamma_h):=A(\gamma_h)
      =\sum_{F\in\mathcal F_h^{\mathrm{int}}}
         \mathcal H^2(F)\sum_{i=1}^N
            |[\gamma_{h,i}]_F|\,|m_i\times\nu_F|,
\end{equation}
where each interior mesh face is counted once. This is the variation \eqref{eq:wall-area} of the piecewise-constant field, not the energy of the auxiliary cell-confined current resolution used to enforce Gau{\ss} zero in Section~\ref{subsec:tetra}.

For the \emph{exact} discrete wall energy, choose a Borel subgradient $q_h(\gamma_h)\in\partial_{H_h}A_h(\gamma_h)$ by assigning $\operatorname{sign} ([\gamma_{h,i}]_F)$ to each oriented face, with $\operatorname{sign}(0)=0$, and summing the resulting oriented face forces in each cell, divided by its volume. For the following wall-force estimate, we strengthen the shape-regularity assumption of Section~\ref{subsec:tetra} by requiring quasi-uniformity. Then,
\begin{equation}\label{eq:wall-discrete-force}
    \|q_h(\gamma_h)\|_H\le\frac{C}{h}
        \quad\text{for every }\gamma_h\in H_h,
\end{equation}
where $C$ depends on the domain, the slip systems and mesh regularity, but not on the slip amplitudes. The estimate follows from the face-area to cell-volume ratio and quasi-uniformity. The latter is not needed for the cell-confined Gau{\ss}-zero identity.

For realized histories in $H_h$, define the reduced energy and full frozen-state payoff as
\begin{equation}\label{eq:wall-discrete-energy}
    E_{\lambda,h}(\gamma_h,\vartheta)
        =E(\gamma_h,\vartheta)+\lambda A_h(\gamma_h),
\end{equation}
and
\begin{equation}\label{eq:wall-discrete-payoff}
    \J_{\lambda,h}(\nu;D\gamma_h)
       =\mathcal D(\nu;[0,\Theta])
          +\int_{[0,\Theta]}
             (S\gamma_h-h+\lambda q_h(\gamma_h),
                                       d\nu)_H,
\end{equation}
respectively, where $\nu\in\M([0,\Theta];H)$ is unrestricted, just as in Section~\ref{sec:game}. The cellwise wall subgradient $q_h$ is regarded as an element of $H$ through the inclusion $H_h\subset H$. No projection of the continuum elastic force is made. The Borel frozen force is bounded for each fixed mesh, so the measure pairing is well-defined. Let $\I_{M,\lambda,h}^{\mathrm{nc}}$ be its diagonal defect with the same $H$-variation budget $M$ as in \eqref{eq:bounded-defect}. Every piecewise-constant realized history satisfies the original \emph{cell-confined} Gau{\ss}-zero convention of Section~\ref{subsec:tetra}. The exact self-energy nevertheless charges only the net jumps \eqref{eq:wall-discrete-area}.

For every fixed mesh and pure history,
\begin{equation}\label{eq:wall-discrete-pointwise}
    \I_{M,0,h}^{\mathrm{nc}}(D\gamma_h)
          =\I_M(D\gamma_h).
\end{equation}
Moreover, directly comparing the two payoffs on the same bounded
competitor set and using \eqref{eq:wall-discrete-force} gives
\begin{equation}\label{eq:wall-discrete-estimate}
    \left|\I_{M,\lambda,h}^{\mathrm{nc}}(D\gamma_h)
                  -\I_M(D\gamma_h)\right|
       \le C\frac{\lambda}{h}
          \Big(M+\int_0^\Theta\|\dot\gamma_h\|_H
                                      \,d\vartheta\Big).
\end{equation}
Along an absolutely continuous cell-amplitude history, the convex
chain rule holds for the selected subgradient:
\begin{equation}\label{eq:wall-discrete-chain}
    \int_0^\Theta(q_h(\gamma_h),\dot\gamma_h)_H\,d\vartheta
       =A_h(\gamma_h(\Theta))
           -A_h(\gamma_h(0)).
\end{equation}
Thus the diagonal payoff uses the \emph{exact} positive line-tension
energy \eqref{eq:wall-discrete-energy}; at $\lambda=0$ it is exactly
the discrete pure game of Section~\ref{subsec:tetra}.

\subsection{Sequential zero-tension limit of the full-path defects}
\label{subsec:wall-zero-tension}

The preceding estimates enable us to extend the relaxation result of Section~\ref{sec:relax} to the geometrical wall game. Specifically, we show that, provided the line tension vanishes sufficiently rapidly relative to the spatial regularization or mesh size, the sequential relaxation of the positive-tension full-path defects recovers exactly the unconstrained hardening defect. The result holds both for smooth continuum histories and for tetrahedral generators with exact interfacial self-energy. We use the same target class $\X_B$, variation budgets and full-trajectory topology \eqref{eq:trajectory-topology} as Section~\ref{sec:relax}. We write $B<{A_0}<M$, where ${A_0}$ denotes the generator budget $A$ of that section, to distinguish it from the instantaneous wall functional $A(\gamma)$. Throughout this section, we assume $\mu_0>0$ and $h\in W^{1,1}(0,\Theta;H)$. 

Let $\lambda_n>0$ and $\varepsilon_n>0$ satisfy the diagonal conditions
\begin{equation}\label{eq:wall-diagonal-scaling}
    \lambda_n\downarrow0,
    \quad
    \frac{\lambda_n}{\varepsilon_n}\to0.
\end{equation}
For tetrahedral generators, let $\{\mathcal T_{h_n}\}$ be a quasi-uniform, shape-regular mesh family with maximum diameters $h_n\downarrow0$, and assume additionally
\begin{equation}\label{eq:wall-mesh-scaling}
    \frac{\lambda_n}{h_n}\to0.
\end{equation}

For $\gamma\in\X_B$ and $\mu=D\gamma$, define the sequential zero-tension envelopes
\begin{equation}
    \overline{\I}_{M,0}^{\mathrm{sm}}(\mu)
    :=
    \inf_{\{\gamma_n\}}
    \liminf_{n\to\infty}
    \I_{M,\lambda_n,\varepsilon_n}^{\mathrm{nc}}
        (D\gamma_n)
\end{equation}
and
\begin{equation}
    \overline{\I}_{M,0}^{\mathrm{tet}}(\mu)
    :=
    \inf_{\{\gamma_{h_n}\}}
    \liminf_{n\to\infty}
    \I_{M,\lambda_n,h_n}^{\mathrm{nc}}
        (D\gamma_{h_n}).
\end{equation}
In the first definition, the infimum is taken over Sobolev Gau{\ss}-zero histories as in Definition~\ref{def:smooth-pure}; in the second, over tetrahedral histories as in \eqref{eq:FE-generator}. In both cases the histories converge to $\gamma$ in the full-trajectory topology \eqref{eq:trajectory-topology}, with converging initial slips, and obey the uniform variation bound
\begin{equation}
    |D\gamma_n|_H([0,\Theta])\le {A_0},
    \quad
    |D\gamma_{h_n}|_H([0,\Theta])\le {A_0},
\end{equation}
respectively. The competitor budget $M$ is held fixed. As before, the infimum over an empty class is $+\infty$.

The continuum envelope uses the Moreau--Yosida regularization of the sharp wall functional, which approaches $A$ pointwise as $\varepsilon\downarrow0$. By contrast, the tetrahedral envelope uses the exact net-jump wall energy at every resolution.

\begin{theorem}[Zero-line-tension relaxation]
\label{thm:wall-zero-tension}
Under the preceding assumptions, for every
$\gamma\in\X_B$, the sequential envelopes satisfy
\begin{equation}\label{eq:wall-zero-envelope}
    \overline{\I}_{M,0}^{\mathrm{sm}}(D\gamma)
    =
    \overline{\I}_{M,0}^{\mathrm{tet}}(D\gamma)
    =
    \I_M(D\gamma).
\end{equation}
In either generating class there exists a full-trajectory recovery sequence on which the positive-tension defect converges to $\I_M(D\gamma)$. Moreover, along every admissible convergent sequence, the stored wall energy vanishes uniformly in time,
\begin{equation}\label{eq:wall-energy-vanishes}
    \begin{aligned}
        \sup_{\vartheta\in[0,\Theta]}
        \lambda_n A_{\varepsilon_n}
            (\gamma_n(\vartheta))
        &\to0 ,
        &&\text{in the continuum class},\\
        \sup_{\vartheta\in[0,\Theta]}
        \lambda_n A_{h_n}
            (\gamma_{h_n}(\vartheta))
        &\to0 ,
        &&\text{in the tetrahedral class}.
    \end{aligned}
\end{equation}
\end{theorem}

\begin{proof}
For a sequence $\gamma_n\to\gamma$ in $C([0,\Theta];H)$ with $\int_0^\Theta\|\dot\gamma_n\|_H\,d\vartheta\le {A_0}$, the norms $\|\gamma_n\|_{C([0,\Theta];H)}$ are bounded by some $R$. By \eqref{eq:wall-defect-estimate},
\begin{equation}\notag
    \left|\I_{M,\lambda_n,\epsilon_n}^{\mathrm{nc}}
                           (D\gamma_n)
                       -\I_M(D\gamma_n)\right|
       \le \frac{\lambda_n}{\epsilon_n}R(M+{A_0})
          \to0.
\end{equation}
For tetrahedral paths, \eqref{eq:wall-discrete-estimate} and $\lambda_n/h_n\to0$ give the analogous estimate, without a continuum force regularization. Proposition~\ref{prop:lower} therefore supplies the lower bound $\I_M(D\gamma)$ for both sequences. For the upper bound, apply Proposition~\ref{prop:recovery} to the target $\gamma$ and take its smooth and tetrahedral Gau{\ss}-zero recovery histories. They obey the same uniform path and variation bounds and satisfy \eqref{eq:defect-recovery}. The preceding estimates show that their positive-tension defects have exactly the same limits. In the tetrahedral case one chooses the recovery diagonal so that $h_n\to0$ while $\lambda_n/h_n\to0$. The statement assumes such a diagonal. This proves the two envelope equalities and recovery statements. For the wall energy, using $0$ as a competitor in \eqref{eq:wall-moreau} gives $A_{\epsilon_n}(\gamma_n) \le\|\gamma_n\|_H^2/(2\epsilon_n)$. In the discrete case, positive one-homogeneity and \eqref{eq:wall-discrete-force} give $A_{h_n}(\gamma_{h_n}) = (q_{h_n}(\gamma_{h_n}), \gamma_{h_n})_H \le C\|\gamma_{h_n}\|_H/h_n$. Both estimates are uniform in time on the convergent paths, and prove \eqref{eq:wall-energy-vanishes}.
\end{proof}

Theorem~\ref{thm:wall-zero-tension} proves a full-trajectory relaxation limit \emph{within the common Section~5 pure class and competitor space}. Its exact pointwise zero-tension trace is the central structural feature. A simultaneous sharp-interface, moving-wall limit would be a different problem unless its rate comparisons can first be shown to reduce to the same frozen $H$-valued comparisons.

\begin{corollary}[Recovery of the unconstrained Nash evolution]
\label{cor:wall-zero-nash}
Under the completed-graph initial stability and loading assumptions of Theorem~\ref{thm:existence}, choose $B<{A_0}<M$ as in Corollary~\ref{cor:eq-recovery}. Then the unique Section~\ref{sec:game} Nash history $\gamma^*$ is the limit of continuum and tetrahedral, Gau{\ss}-zero positive-line-tension pure histories whose bounded diagonal defects tend to zero. Conversely, any convergent sequence of such pure histories with the stated uniform variation budget and vanishing defects has a Section~\ref{sec:game} equilibrium as its limit, hence $\gamma^*$ when its initial data agree.
\end{corollary}
\begin{proof}
Use Theorem~\ref{thm:wall-zero-tension} and Corollary~\ref{cor:eq-recovery}. For the converse apply the lower bound and Lemma~\ref{lem:bounded-defect}, followed by uniqueness in Theorem~\ref{thm:existence}.
\end{proof}

\begin{remark}[Zero-line-tension relaxation and the unconstrained game] \label{rem:wall-zero-tension-identification}
{\rm The preceding analysis shows that the unconstrained hardening slip game of Section~\ref{sec:game} is the full-trajectory sequential relaxation of the vanishing-line-tension limit of the resolved geometrical cell-wall game of Section~\ref{sec:wall-game}. Equivalently, under the stated resolution scaling and variation bounds, the positive-line-tension diagonal defects converge in the full-trajectory relaxation sense to the unconstrained hardening defect.} \hfill$\square$
\end{remark}

\begin{remark}[Abstract resolved wall game]
{\rm The Moreau--Yosida regularization and the exact tetrahedral wall formulation may be regarded as two concrete realizations of an abstract resolved geometrical wall game. Indeed, both formulations are characterized by an instantaneous wall functional $A_r$ and an associated $H$-valued wall force $q_r$, where $r$ denotes a generic spatial resolution parameter. The corresponding full-trajectory payoff takes the common form
\begin{equation}
    \mathcal J_{\lambda,r}(\nu;\mu)
    =
    \mathcal J(\nu;\mu)
    + \lambda \int_{[0,\Theta]}
        (q_r(\gamma),d\nu)_H.
\end{equation}
The particular means of resolving the wall force is immaterial to the zero-tension relaxation argument, provided that
\begin{equation}
    \lambda_n
    \sup_{\vartheta\in[0,\Theta]}
    \|q_{r_n}(\gamma_n(\vartheta))\|_H
    \to 0
\end{equation}
along admissible convergent histories and that the generating class affords the lower-bound and recovery properties of Section~5. The conditions $\lambda_n/\varepsilon_n\to0$ and $\lambda_n/h_n\to0$ are two particular sufficient conditions for the vanishing of the wall-force perturbation. The agreement of the resulting sequential envelopes thus attests to the independence of the relaxed zero-tension game from these two particular realizations of the wall energy and its driving force. No such equivalence is asserted at finite positive line tension.} \hfill$\square$
\end{remark}

\section{Summary and concluding remarks}\label{sec:discussion}

The aim of the preceding work has been to develop a variational theory of the evolution of dislocation cell structures in ductile single crystals under general loading histories. To this end, we have adopted a full-trajectory game-theoretical formulation of single-crystal plasticity, adapted from \cite{ortiz2026microstructure}, with microstructure formation driven by a geometrical constraint motivated by the steric interactions of dislocations. At fixed positive slip hardening, we have established the existence and uniqueness of the unconstrained Nash evolution and shown that the imposition of a vanishing pairwise Gau{\ss} interaction, under the specified cell-confined resolution of dislocation currents, entails no additional cost upon full-trajectory relaxation. In particular, the formation of sufficiently fine cell structures enables the crystal to beat the Gau{\ss} constraint while retaining the full crystallographic dissipation and hardening history. We have subsequently extended the formulation to account for dislocation line tension by means of a compatible geometrical wall game and established that its sequential zero-tension relaxation recovers exactly the unconstrained evolution. The analysis, based throughout on full-trajectory lower bounds and recovery constructions, thus provides an evolutionary counterpart to the relaxation theory of dislocation microstructures developed within deformation theory of plasticity, without recourse to incremental minimization or energetic-solution principles.

The introduction of fixed positive quadratic slip hardening achieves two separate purposes. Analytically, the reduced Schur complement becomes uniformly positive on the Hilbert slip space. This gives the projection estimate \eqref{eq:residual-differential}, the full-path measure-equilibrium theorem, uniqueness, and the vanishing-defect temporal approximations, following the structure of \cite[Section~4.2]{ortiz2026microstructure}. The anisotropic crystallographic dissipation requires only the explicit support-function and projection modifications made in Section~\ref{sec:game}. No incremental minimization or alternative evolution principle enters.

Geometrically, the added hardening term is local in $\gamma$ and does not charge spatial derivatives. It is therefore continuous under the strong $L^2$ cellwise and smooth recovery used in Section~\ref{sec:relax}. The scalar Gau{\ss} constraint, under the chosen cell-confined convention, has zero additional relaxed cost. The resulting equality is one of full-path \emph{bounded Nash defects}; the unrestricted defect may equal $+\infty$ on arbitrarily small non-equilibrium perturbations.

The introduction of dislocation line tension in Section~\ref{sec:wall-game} adds a physically motivated, slip-system-resolved self-energy without changing the kinematics or the frozen-state comparisons of the underlying game. The wall energy accounts for net slip jumps and their crystallographic orientations, whereas the Gau{\ss} constraint continues to use the specified cell-confined resolution. For continuum generators the Moreau--Yosida regularization makes the wall force $H$-valued; for tetrahedral generators the energy is the exact net-jump wall energy and the discrete force is an $H$-valued subgradient. At zero tension both games reduce exactly to their respective pure games. Moreover, Theorem~\ref{thm:wall-zero-tension} identifies their sequential full-trajectory envelopes with the unconstrained hardening defect when $\lambda_n\downarrow0$ with $\lambda_n/\epsilon_n\to0$ in the continuum case or $\lambda_n/h_n\to0$ for shape-regular, quasi-uniform tetrahedral meshes, under the common trajectory topology and variation bounds. The additional stored wall energy then vanishes uniformly along the convergent bounded paths. Thus the unconstrained Nash history is also recovered by positive-line-tension pure almost-equilibria, as stated in Corollary~\ref{cor:wall-zero-nash}.

The physical significance of positive line tension is that it introduces a spatial length scale and a cost of refinement wherever refinement increases dislocation content. In deformation theory, competition between this cost and bulk or boundary constraints gives rise to distinct microstructural regimes and size-dependent response \cite{OrtizRepetto1999, OrtizRepettoStainier2000, AubryOrtiz2003, ContiOrtiz2005}. The analogous balance in the present evolutionary setting remains to be established. In particular, neither the convex bulk hardening energy alone nor the zero-tension relaxation theorem proves a refinement incentive, a finite cell size, or Hall--Petch scaling under general loading. Moreover, the anisotropic wall energy does not control all wall area, since some crystallographic orientations carry no dislocation content for a given slip jump. Smooth motion at finite resolution is included in the pure class subject to the Gau{\ss} constraint, but sharp moving walls generally give rise to spatially singular slip rates and require a separate spacetime measure formulation if such rates are to be admitted as frozen competitors.

There are also deliberate limitations. The model has a strongly enforced Dirichlet condition and finite-energy slips in $L^2(\Omega;\R^N)$. It does not retain spatially singular plastic strains or plastic boundary concentrations from the perfect-plasticity theory, whose natural functional settings include bounded deformation and measure-valued strains \cite{TemamStrang1980, AmbrosioCosciaDalMaso1997, DalMasoDeSimoneMora2006}. The initial slip itself is now observable, because it contributes to the hardening energy. The relaxation result concerns scalar Gau{\ss} interaction with specified cell-contained dislocation-current closures, not literal nonintersection of all dislocation cores. Gradient energies, such as those in \cite{Gurtin2000}, transmission rules across element faces, or a different notion of geometric linking could alter the relaxed constraint. The coefficient $\mu_0>0$ is fixed throughout; no limiting argument in $\mu_0$ is undertaken.

The physical picture underlying the cellular construction is that of dislocations nucleating at distributed point sources, expanding under the resolved shear stresses and becoming mutually entangled upon impingement. The resulting source domains provide a natural physical interpretation of the cell-confined resolution employed in the analysis. In the absence of dislocation self-energy, the analysis shows that such cellular accommodation can satisfy the resolved Gau{\ss} constraint without additional cost at the level of the relaxed evolutionary game. In this precise sense, \emph{cells beat Gau{\ss}}.

\section*{Acknowledgements}
The financial support of the \emph{Centre Internacional de M\`etodes
Num\`erics a l'Enginyeria} (CIMNE) of the \emph{Universitat Polit\`ecnica
de Catalunya} (UPC), Spain, through the \emph{UNESCO Chair for Numerical
Methods in Engineering} is gratefully acknowledged.

\end{document}